\documentclass[a4paper,11pt]{article}
\usepackage{iftex}
\ifPDFTeX
  \usepackage[T1]{fontenc}
  \usepackage[utf8]{inputenc}
\fi
\PassOptionsToPackage{hyperfootnotes=false}{hyperref}
\usepackage{jheppub}
\usepackage{mathtools}
\usepackage{booktabs,enumitem,xcolor,tikz}
\usetikzlibrary{arrows.meta}

\definecolor{jhepblue}{HTML}{1F4E79}
\definecolor{jhepred}{HTML}{9B2C2C}

\hypersetup{
  colorlinks=true,
  linkcolor=blue!60!black,
  citecolor=blue!60!black,
  urlcolor=blue!60!black,
  bookmarksnumbered=true,
  pdftitle={Giant graviton expansions for tubular D3-branes from correlated residues},
  pdfsubject={Giant graviton expansion and D1-brane resummation in the Schur index of a bare magnetic line}
}

\setlist{nosep,leftmargin=1.9em,topsep=4pt}
\allowdisplaybreaks[1]
\DeclareMathOperator{\Res}{Res}
\newcommand{\ord}{\operatorname{ord}_t}
\newcommand{\PE}{\operatorname{PE}}
\newcommand{\CT}{\operatorname{CT}}
\newcommand{\diag}{\operatorname{diag}}
\newcommand{\tr}{\operatorname{tr}}
\newcommand{\e}{\mathrm{e}}
\newcommand{\U}{\mathrm{U}}
\newcommand{\bZ}{\mathbb Z}
\newcommand{\bC}{\mathbb C}
\newcommand{\poch}[2]{(#1;#2)_\infty}
\newcommand{\dd}{\,\mathrm d}
\newcommand{\Arx}[1]{\href{https://arxiv.org/abs/#1}{\texttt{arXiv:#1}}}

\title{Giant graviton expansions for tubular D3-branes from correlated residues}

\author[a]{Peng Yang}
\author[a,b,c,1]{and Kilar Zhang\note{Corresponding author.}}

\affiliation[a]{Department of Physics and Institute for Quantum Science and Technology, Shanghai University, 99 Shangda Road, Shanghai 200444, China}
\affiliation[b]{Shanghai Key Lab for Astrophysics, Shanghai Normal University, 100 Guilin Road, Shanghai 200234, China}
\affiliation[c]{Shanghai Key Laboratory of High Temperature Superconductors, Shanghai 200444, China}

\emailAdd{yangpeng522@shu.edu.cn}
\emailAdd{kilar@shu.edu.cn}

\abstract{We derive an exact giant graviton expansion for the Schur index of a bare 't~Hooft line in four-dimensional $\mathcal{N}=4$ $\U(N)$ super Yang--Mills theory. For a tubular D3-brane carrying $k$ units of electric flux, arbitrarily many diametral D1-branes contribute at the same order in the radial fugacity when $2k$ giants wrap the same cycle. After meromorphic continuation of the D1-brane sums at fixed wrapping numbers, the first missing term comes from $k$ giants on each of the two cycles. We obtain the corrections to all orders from a second family of poles in the rank fugacity. For a single tube we subtract one joint residue of the original integrand, fixing $k$ eigenvalues in each of the two giant graviton integrals. At $k=1$ we recover the fundamental-string expansion term by term, with the string counted only once. We extend the expansion to concentric tubes at fixed relative holonomies.}

\keywords{AdS-CFT Correspondence, D-Branes, Supersymmetric Gauge Theory,\hfil\break Wilson, 't~Hooft and Polyakov loops}

\begin{document}
\maketitle
\raggedbottom

\section{Introduction}\label{s:introduction}
\addtocontents{toc}{\protect\enlargethispage{2.8\baselineskip}}

In the AdS/CFT correspondence \cite{Maldacena,GKP,Witten}, a tubular D3-brane wrapping $\mathrm{AdS}_2\times S^2$ with $k$ units of electric flux is usually associated with a Wilson line in the symmetric $k$-box representation of $\U(N)$ \cite{DF,GP1,GP2}.\footnote{The corresponding probe for an antisymmetric representation is a D5-brane \cite{YamD5}. See \cite{YamSemi,FPZ,FMPZ} for semiclassical corrections and \cite{DEG,HO} for bubbling geometries.} The S-dual 't~Hooft line has magnetic charge $(k,0,\ldots,0)$ \cite{Kapustin,KW}. At large $N$ the \emph{bare} Schur index of this line in four-dimensional $\mathcal{N}=4$ super Yang--Mills theory equals the product of the bulk supergravity index and the index of the tube \cite{ISZ}. The latter includes D1-branes stretched along diameters of the $S^2$ \cite{IS}. For $N,k\ge2$ the full index includes monopole bubbling in addition to this unscreened contribution \cite{GOP,IOT,GKL,BDM,Br}.

Finite-$N$ corrections to the superconformal index \cite{Romelsberger,KMMR} admit an expansion in giant gravitons \cite{AI19,AFIM20,Im21,GL}. These are D3-branes wrapping $S^3\subset S^5$ \cite{MST,GMT,Mikhailov}, and the expansion includes their open-string excitations \cite{BHLN,BBFH,dMK,Lee22}. In the Schur limit \cite{GRRY1,GRRY2,BeemVOA} two species of giants contribute \cite{AFIM20}. Semiclassical D3-brane fluctuations reproduce the leading correction \cite{BCBSem,GvM}. For Wilson lines in large representations see \cite{II,Bec24b}.

For the bare 't~Hooft line one has to sum over both giant gravitons and D1-branes. In the examples of \cite[Sec.~4]{ISZ}, summing over D1-branes at fixed wrapping numbers gives numerical agreement with the localization integral for fewer than $2k$ giants. One possible source of the discrepancy at $2k$ giants is the choice of integration contours \cite[Sec.~6]{ISZ}.

At fixed D1-brane number the expansion follows from Theorem~2 of \cite{AB}. The analysis in \cite[Sec.~4.3]{AB} traces the discrepancy to the order of summation. For $K$ giants of one species, the counting argument given there predicts a shift of $2k-K$ in the leading power of the radial fugacity $t$ for each additional D1-brane. At $K=2k$ arbitrarily many D1-branes contribute at the same order, and for $K>2k$ the leading power decreases without bound. This leaves open the resummation at fixed wrapping numbers for $K\ge2k$.

In this paper we derive the expansion at fixed wrapping numbers from the localization integral. By computing the leading term at fixed D1-brane number, we prove the shift $2k-K$ for arbitrary $K$ (Section~\ref{ss:loss}). After meromorphic continuation of the D1-brane sums, the first correction occurs in the mixed sector with $k$ giants of each species, where both D1-brane sums are well defined order by order in $t$.

For a single tube we obtain the correction by subtracting a joint residue of the original giant graviton integrand, pinning $k$ eigenvalues in each worldvolume integral. At $k=1$ the subtraction prevents double counting of the fundamental string \cite{MaldacenaWL,RY}, which can end on either species of giant \cite{ImF1,Bec24a}.

\begin{samepage}
Let $x=tu$, $y=t/u$, $q=xy=t^2$, and $R=N-1$, with $u$ the flavor fugacity. The bare index divided by its large-$N$ limit (including the D1-brane gas) is $\sum_{m\ge0}\mathcal G_m(R)$, where
\begin{equation}\label{eq:levelintro}
 \mathcal G_m(R)=\sum_{a+b=m} y^{aR}x^{bR}q^{ab}\,\mathcal C_{ab}.
\end{equation}
Here $a$ and $b$ are the wrapping numbers of the $y$ and $x$ giants, respectively, and $q^{ab}$ is the contribution of strings at their intersection. Denoting the meromorphically continued integrals of \cite[eq.~(64)]{ISZ} by $F_a^y$ and $F_b^x$, we find
\begin{equation}\label{eq:recipe}
 \mathcal C_{ab}=F^y_a F^x_b+
  \mathbf{1}_{a,b\ge k}\,q^{k^2-k(a+b)}
       \mathcal{H}(q^k)\,G^y_{a-k}G^x_{b-k}.
\end{equation}
\end{samepage}
\noindent
The integrals $G^y_{a-k}$ and $G^x_{b-k}$ include the interaction of the $k$ pinned eigenvalues at each node with the remaining ones (Section~\ref{s:pin}). Here $F_0^y=F_0^x=G_0^y=G_0^x=1$ and $\mathcal H$ is given in \eqref{eq:theta}. The unrefined limit $u=1$ is taken after summing over $a+b=m$ in \eqref{eq:levelintro}. For $R\ge0$ and generic $u$, the error after level $g-1$ starts at $t^{g(g+R)}$ for $g\ge1$.

To obtain \eqref{eq:recipe} we separate two families of poles in the fugacity conjugate to $R$ before setting the D1-brane fugacity $D$ to $q^k$. The first family gives the continued product $F_a^y F_b^x$, while the second starts in the $(k,k)$ sector with rank weight $D^R=y^{kR}x^{kR}$. In each sector its contribution to \eqref{eq:levelintro} is minus the joint residue.

The two terms in \eqref{eq:recipe} are outer products. Since the minor with row and column labels $0,k$ is $q^{-k^2}\mathcal H(q^k)$, the coefficient matrix has rank two at generic fugacities. Independent contours depending only on the respective node ranks would give rank one.

In Section~\ref{s:setup} we express the localization integral in terms of a finite transfer matrix and organize the poles in the rank fugacity by total wrapping number. In Section~\ref{s:poles} we evaluate the two families of poles giving \eqref{eq:recipe} and extend the expansion to concentric tubes. Sections~\ref{s:contours} and~\ref{s:packet} relate the second family to the joint residue and describe the modification of the endpoint factors when the two ends lie on different tubes.

\section{From localization to poles in the rank fugacity}\label{s:setup}

Throughout the paper we write $x=tu$, $y=t/u$, and $q=xy=t^2$, and define
\begin{equation}\label{eq:letters}
 A=\frac{(1-x)(1-y)}{1-q},\quad f=1-A,\quad H=A^{-1},\quad
 \PE[B]=\exp\sum_{n\ge1}\frac{B(x^n,y^n,\ldots)}{n}.
\end{equation}
In a plethystic exponential all fugacities are raised to the indicated power, and a minus sign denotes a signed multiplicity. Our conventions for the $q$-Pochhammer symbol and the theta function are
\begin{equation}\label{eq:pochtheta}
 (w;p)_n=\prod_{j=0}^{n-1}(1-wp^j),\qquad \theta(w;p)=\poch{w}{p}\poch{p/w}{p},
\end{equation}
where $\theta(w;p)$ omits the factor $\poch{p}{p}$. We write $[z^n]F$ for the coefficient of $z^n$ in $F$ and $\ord F$ for its leading power of $t$ at generic $u$. The symbol $\mathbf{1}$ denotes an indicator function, as in \eqref{eq:recipe}. In the defining chamber the constant term in $\mathbf w$ is given by the unit-torus integral $\CT_{\mathbf w} F=\oint\prod_\ell \frac{\dd w_\ell}{2\pi i w_\ell}\,F(\mathbf w)$.\footnote{In the conventions of \cite{ISZ}, $R$ is $N_0$, $I_\infty$ is $I_{\mathrm{sugra}}$, and our wrapping numbers $(a,b)$ correspond to $(m_y,m_x)$.}

\subsection{Bare multi-tube integral and large-rank limit}\label{ss:bare}

We use the Schur limit of the line operator index \cite{GKL,CGS,GLPW}. For exact results on Wilson lines see \cite{Drukker15,HO_N2starL,HO2} for $\U(N)$ and \cite{HLO_BCD} for other classical groups. Related indices with boundaries and interfaces are discussed in \cite{HLO,HO_bdy,HO_int}.

We consider a magnetic line with $r$ positive charges $k_1\ge\cdots\ge k_r\ge1$ and $R=N-r$ zero charges. We call $R$ the neutral rank and denote the holonomies of the charged and neutral colors by $z_i$ and $w_\ell$, respectively. The factor for an ordered off-diagonal root at zero flux difference, including the Haar measure, is
\begin{equation}\label{eq:phi}
 \phi(w)=\PE[-Aw]=
 \frac{\poch{w}{q}\poch{qw}{q}}{\poch{xw}{q}\poch{yw}{q}},
 \qquad I_1=\PE[f],\qquad
 I_\infty=\frac{\poch{q}{q}}{\poch{x}{x}\poch{y}{y}} .
\end{equation}
The degree-zero factor $1-w$ is kept in polynomial form. For $R\ge0$, the integral over the neutral colors with insertion $h$ is
\begin{equation}\label{eq:I}
 I_R[h]=\frac{I_1^R}{R!}\CT_{\mathbf w}
 \prod_{\ell\ne j}\phi(w_\ell/w_j)\prod_{\ell=1}^R h(w_\ell),
 \qquad I_0[h]=1 .
\end{equation}
For $h=1$ this reduces to the ordinary Schur index \cite{BDF,PP,HO_N2star}, whose giant graviton expansion was studied in \cite{BCB23,BCB24}. We set $I_R[h]=0$ for $R<0$, a convention which leads to identities among the giant graviton contributions at negative $R$ (Appendix~\ref{ap:tests}).

Define the sources and the integral over the charged colors by
\begin{align}
 \delta_i^+ &=t^{k_i}/z_i,\qquad \delta_i^-=t^{k_i} z_i,\qquad
 h(w)=\prod_{i=1}^r\phi(\delta_i^+ w)\phi(\delta_i^-/w),\label{eq:h}\\
 \mathcal{E}_{\mathbf k}[B]&=
 \frac{I_1^r}{\prod_j \mu_j!}\CT_{\mathbf z}
 \left[B\prod_{i\ne l}\phi(t^{|k_i-k_l|}z_i/z_l)\right],\label{eq:E}
\end{align}
where $\mu_j$ are the multiplicities of the distinct positive charges. The bare index of \cite[eqs.~(48), (76)--(80)]{ISZ} is then
\begin{equation}\label{eq:bare}
 I^{\mathrm{bare}}_{N,\mathbf k}=\mathcal{E}_{\mathbf k}[I_R[h]] .
\end{equation}
Shifting all magnetic charges by a common integer leaves the root factors unchanged. For a single tube $\mathcal E_{\mathbf k}$ simply multiplies by $I_1$.

In the large-$R$ limit, $I_R[h]$ approaches
\begin{equation}\label{eq:stable}
 I_{\mathrm{st}}[h]=\lim_{R\to\infty} I_R[h]
 =I_\infty\PE\left[A\sum_{i,j}\delta_i^+\delta_j^-\right].
\end{equation}
To see this directly, set $p_n=\sum_{\ell=1}^R w_\ell^n$. Pulling out the Haar measure puts the integrand in the form $\exp\sum_{n\ge1}\big(f_n p_n p_{-n}-A_n\sum_i[(\delta_i^+)^n p_n+(\delta_i^-)^n p_{-n}]\big)/n$, where a subscript $n$ denotes the Adams operation raising all fugacities to the $n$-th power. At bounded radial degree only finitely many power sums contribute. In the stable range, Schur orthogonality diagonalizes the Haar pairing with norms $\prod_n n^{m_n} m_n!$, so Gaussian contraction produces $(1-f_n)^{-1}$ and source covariance $n/(1-f_n)$ for each $n$, giving \eqref{eq:stable}.

We can read off the wrapping numbers from the dependence on $R$. For example, a term proportional to $y^{aR}x^{bR}$ gives a pole of $\sum_{R\ge0}z^R I_R[h]$ at $z=(y^a x^b)^{-1}$. To find the poles we use the free-fermion representation of the Schur index \cite{BDF,Drukker15}. Its relation to the giant graviton expansion was developed in \cite{Murthy,LR,Eniceicu,Huang}.\footnote{For the underlying determinantal methods see \cite{BO,OR,Borodin,BB}. The Fredholm determinant expansion of \cite{Murthy} also follows from eigenvalue instantons \cite{CMT_eig}.} For the source \eqref{eq:h}, the shift conjugation of \cite[App.~C]{AB} gives a band matrix of width $2r+1$, independent of $R$. At $r=0$ we recover the source-free expansion of \cite{Huang}.

\subsection{Finite-band transfer matrix}\label{s:transfer}

Let $S e_j=e_{j+1}$ on $j\in\bZ$. For auxiliary fugacities $\xi,\eta$ define diagonal matrices $X,Y$ with entries $X_j=\xi x^j$ and $Y_j=\xi\eta q^j$. By the Frobenius determinant and Andr\'eief identity in the convention of \cite[eqs.~(C.1)--(C.5)]{AB},
\begin{align}
 \mathcal Z(\xi,\eta)
 &=\theta(-\xi\eta;q)\det\left[1+\frac{X}{1+Y}h(S)\right]\notag\\
 &=\sum_{R\ge0}\xi^R x^{\binom R2}
       \theta(-\xi\eta x^R;q)\, I_R[h].\label{eq:grand}
\end{align}
The Fourier kernel $\sum_{j\in\bZ} x^j w^j/(1+\xi\eta q^j)$ on $|q|<|xw|<1$ has determinant at $w=w_i/w_j$ equal to the density of \eqref{eq:I} (without $h$ or $1/R!$) times $x^{\binom R2}\theta(-\xi\eta x^R;q)/\theta(-\xi\eta;q)$. Expanding in principal minors gives \eqref{eq:grand}, and the Jacobi triple product gives $[\xi^R\eta^0]\mathcal Z=x^{\binom R2} I_R[h]/\poch{q}{q}$.

Set $\mathcal L_0=1+Xh(S)+Y$. The determinant of its finite section on $[-M,L)$, divided by $\prod_{-M\le j<0}Y_j$, tends to $\mathcal Z$ since the normalized diagonal product for $1+Y$ approaches $\theta(-\xi\eta;q)$ and $X_j/(1+Y_j)$ decays at both ends. We temporarily replace $\delta_i^\pm$ by $\epsilon\delta_i^\pm$ so that the Toeplitz matrices have finite bandwidth at each order in $\epsilon$. Writing $\log h(w)=\sum_{n>0}(a_n w^n+b_n w^{-n})$, define
\begin{align}
 \log\psi(w)&=\sum_{n>0}\frac{-a_n x^n w^n+b_n w^{-n}}{1-x^n},
 &a_n&=-\frac{A_n}{n}\sum_i(\epsilon\delta_i^+)^n,\quad
 b_n=-\frac{A_n}{n}\sum_i(\epsilon\delta_i^-)^n,\label{eq:psidef}\\
 P(w)&=\prod_i(1-\alpha_i w)(1-\beta_i/w),
 &\alpha_i&=\epsilon\delta_i^+/y,\qquad \beta_i=\epsilon\delta_i^-,\\
 Q(w)&=\prod_i(1-y\alpha_i w)(1-y\beta_i/w).
\end{align}
The shift conjugation of \cite[App.~C]{AB} and its specialization to the tubular source read
\begin{equation}\label{eq:psiid}
 \frac{\psi(w/x)}{\psi(w)}=h(w)^{-1},\qquad
 \frac{\psi(w/q)}{\psi(w)}=\frac{Q(w)}{P(w)} .
\end{equation}
On the full lattice, conjugating $\mathcal{L}_0$ produces the finite-band operator
\begin{equation}\label{eq:band}
 \mathcal{L}_1=\psi(S)\mathcal{L}_0\psi(S)^{-1}P(S)=(1+X)P(S)+YQ(S).
\end{equation}

In the normalized finite-section determinants on $[-M,L)$, replacing $\mathcal{L}_0$ by $\mathcal{L}_1$ multiplies the limit by a scalar independent of $\xi$ and $\eta$,
\begin{equation}\label{eq:boundary}
 \mathcal{B}=\frac{\PE\big[-A\sum_{i,j}y\alpha_i\beta_j\big]}
                   {\prod_{i,j}(1-\alpha_i\beta_j)} ,
\end{equation}
where the products include multiplicities and $y\alpha_i\beta_j$ carries $\epsilon^2$. At each order in $\epsilon$, the calculation of this factor reduces to two half-line Toeplitz determinants, one at each end of the lattice (Appendix~\ref{ap:boundary}).

\paragraph{Band determinant as a matrix word.}
For a band symbol $B(w)=\sum_{\ell=-r}^r B_\ell w^\ell$, define $B_*(\rho)=\rho^r B(1/\rho)/B_{-r}$ and let $C(B)$ be the $2r\times 2r$ companion matrix with first row $-(B_{-r+1},\ldots,B_r)/B_{-r}$ and subdiagonal ones. Set
\begin{equation}\label{eq:Tmap}
 \mathsf{T}(B)=(-1)^r B_{-r}\,\bigwedge\nolimits^r C(B),
 \qquad U=\mathsf{T}(P),\qquad V=\mathsf{T}(Q).
\end{equation}
For one tube $U$ and $V$ are $2\times2$ matrices, given up to similarity in \eqref{eq:singleUV}. Since every $r\times r$ minor uses the first row at most once, $\mathsf{T}(B)$ is linear in $B$ and extends polynomially to $B_{-r}=0$ (with $\mathsf{T}(B)=B_0$ for $r=0$). If row $j$ has symbol $B^{(j)}$, the band determinant on $[-M,L)$ equals
\begin{equation}\label{eq:section}
 E^*\mathsf{T}(B^{(L-1)})\cdots \mathsf{T}(B^{(-M)})E,\qquad
 E=e_1\wedge\cdots\wedge e_r .
\end{equation}
Let $w=(w_{-M},\ldots,w_{L+r-1})$ and $f_j=\sum_{\ell=-r}^r B^{(j)}_\ell w_{j-\ell}$ for $-M\le j<L$, with $w_i=0$ for $i<-M$. Denote the first and last $r$ entries of $w$ by $w_{\mathrm{L}}$ and $w_{\mathrm{R}}$. The map $w\mapsto(w_{\mathrm{L}},f)$ is triangular with determinant $\prod_j B^{(j)}_{-r}$, while the determinant of $w\mapsto(f,w_{\mathrm{R}})$ is the band determinant. At fixed $f$, the companion matrix $C(B^{(j)})$ advances $(\delta w_{j+r-1},\ldots,\delta w_{j-r})^{\mathrm t}$ by one site. Thus $\partial w_{\mathrm{R}}/\partial w_{\mathrm{L}}$ is the upper-left $r\times r$ block of the companion product with both rows and columns reversed. Its determinant is the minor selected by $E$, and moving $w_{\mathrm{R}}$ past $f$ gives the sign $(-1)^{r(M+L)}$ in \eqref{eq:section}.

In \eqref{eq:band}, each site $j$ chooses among $Y_j V$, $X_j U$, and $U$, which we label $\mathsf{a},\mathsf{b},\mathsf{c}$ in increasing site order. Extracting $[\xi^R\eta^0]$ after dividing by $\prod_{-M\le j<0} Y_j$ fixes their counts to $M$, $R$, and $L-R$. The sorted word $\mathsf{a}^M\mathsf{b}^R\mathsf{c}^{L-R}$ (in increasing site order) carries $x^{\binom R2}$, and a general word acquires the inversion weight
\begin{equation}\label{eq:inv}
 y^{\#(\mathsf{b}<\mathsf{a})}\, x^{\#(\mathsf{c}<\mathsf{b})}\, q^{\#(\mathsf{c}<\mathsf{a})} ,
\end{equation}
where each count records pairs in which the first letter appears earlier. Matrices act on columns, so later sites multiply on the left.

\paragraph{The spectrum and the infinite lattice.}\label{ss:roots}
Since $R$ counts the letters $\mathsf b$, each insertion of $\mathsf b$ contributes $zU$ times its inversion weight to the rank generating function. Summing over insertions at a fixed position thus gives a resolvent of $U$. For generic sources the $2r$ roots of $P_*$ split into $r$ small roots $\alpha_i$ and $r$ large roots $\beta_i^{-1}$. In the eigenbasis $v_j=(\rho_j^{2r-1},\ldots,\rho_j,1)^{\mathrm{t}}/P_*'(\rho_j)$, $r$-fold wedges are labelled by subset pairs $T=(I,J)$ recording the small roots included and large roots omitted, with $s_T=|I|=|J|$. The vacuum $0=(\varnothing,\varnothing)$ selects all $r$ large roots. In this basis
\begin{align}
 U_{TT}=\lambda_T
 &=\prod_{i\in I}\alpha_i\prod_{j\in J}\beta_j
   =\epsilon^{2s_T} t^{c_T} u^{s_T} w_T,\label{eq:lambda}\\
 c_T&=\sum_{i\in I} k_i+\sum_{j\in J} k_j-s_T\ge s_T,\qquad
 w_T=\prod_{j\in J}z_j\bigg/\prod_{i\in I}z_i ,\label{eq:cTwT}
\end{align}
while $V$ has eigenvalues $y^{2s_T}\lambda_T$. Both matrices have a simple eigenvalue $1$, and every other eigenvalue has positive radial order.

Since $C(Q)$ and $C(P)$ differ only in the first row, $C(Q)C(P)^{-1}-1$ has image in the span of $e_1$. In the $r$-th exterior power all terms replacing two or more vectors by $e_1$ vanish, and using $e_1=\sum_j v_j$ by interpolation we obtain
\begin{equation}\label{eq:W}
 W=VU^{-1}= y^r\,1-\mathrm{d}\Gamma(\mathbf{1}\,b^{\mathrm{t}}),\qquad
 b_{\rho_j}=\frac{y^r Q_*(\rho_j)}{\rho_j P_*'(\rho_j)}
     =\left.\frac{Q(1/\rho)}{\rho\,\partial_\rho P(1/\rho)}
       \right|_{\rho=\rho_j},
\end{equation}
where $\mathbf{1}$ is the column of ones and $\mathrm{d}\Gamma$ sums the one-body action over all $r$ wedge slots. Thus $V$ changes $s_T$ by at most $1$. Every entry $b_{\rho_j}$ has nonnegative radial order and is regular at $\epsilon=0$, since $\epsilon$ enters only through products $\alpha_i\beta_j$ of positive radial order.

For $r>0$, let $k_*=\min_i k_i$ and let $S_*=\{i:k_i=k_*\}$ label the tubes of smallest charge. As $t\to 0$, \eqref{eq:W} reduces to
\begin{equation}\label{eq:b-limit}
 \left.b_{\alpha_i}\right|_{t=0}=
 l_i=\prod_{j\in S_*\setminus\{i\}}(1-z_i/z_j)^{-1},
 \qquad
 \left.b_{\beta_i^{-1}}\right|_{t=0}=
 -r_i=-\prod_{j\in S_*\setminus\{i\}}(1-z_j/z_i)^{-1}
 \quad (i\in S_*),
\end{equation}
with all other entries vanishing and $\sum_{i\in S_*} l_i = \sum_{i\in S_*} r_i = 1$. Writing $W_*=W|_{t=0}$, the one-body map in \eqref{eq:W} has rank one and trace zero at $t=0$, giving
\begin{equation}\label{eq:nil}
 (W_*)_{00}=1,\qquad W_*^2=0 \qquad (r>0),
\end{equation}
and simply $W_*=1$ for $r=0$.

Let $p$ project onto the vacuum component in the $U$ eigenbasis, and take $v$ to be a right eigenvector of $V$ at eigenvalue $1$ whose vacuum component is a unit with constant term $1$, for example $\lim_{n\to\infty} V^n e_0$ by \eqref{eq:nil} (for $r=0$, $p=v=1$). For each word with $R$ letters $\mathsf b$ we multiply the weight \eqref{eq:inv} by the matrix element $p\,M_{L-1}\cdots M_{-M}v$, with $M_j=V$ for $\mathsf a$ and $M_j=U$ otherwise. Denote the sum in the limit $M,L-R\to\infty$ by $W_R$, and set $W_R=0$ for $R<0$.

At bounded inversion cost, the initial run of $V$'s and the final run of $U$'s grow without bound as $M,L-R\to\infty$. Projection onto their unit eigenspaces replaces $E$ and $E^*$ in \eqref{eq:section} by multiples of $v$ and $p$, respectively. The two factors are independent of $R$ and nonzero for generic sources by the Vandermonde formula.

The factor $x^{\binom R2}$ of the sorted word cancels the same factor in $[\xi^R\eta^0]\mathcal Z$ from \eqref{eq:grand}. By \eqref{eq:boundary}, the word sum including both boundary factors is $\mathcal B I_R[h]/\poch{q}{q}$, as in \eqref{eq:raw}. Since $I_0[h]=1$ and $W_0=1+O(t)$, dividing by the $R=0$ result gives
\begin{equation}\label{eq:word}
 I_R[h]=W_R/W_0 .
\end{equation}
The nonvacuum eigenvalues have positive order in both $\epsilon$ and $t$, so we can take the projections at fixed $\epsilon$ degree. Since each $\delta_i^\pm$ has positive radial order, $I_R[h]$ is polynomial in $\epsilon$ at each order in $t$. We henceforth set $\epsilon=1$.

When roots coincide, the eigenbasis can become singular. The eigenvalue $1$ of each transfer matrix remains simple for $0<|x|,|y|<1$ and $|z_i|=1$, so we can use its spectral projector in the companion basis to evaluate \eqref{eq:word} directly (Appendix~\ref{ap:raw}).

\subsection{Rank poles and the truncation error}\label{s:annuli}

We now sum the words with weight $z^R$. Removing the $R$ letters $\mathsf b$ leaves a lattice path from $(b,a)=(0,M)$ to $(L',0)$, where $L'=L-R$. Here $a$ counts the $\mathsf a$ steps still to come and $b$ the $\mathsf c$ steps already taken. A vertical step lowers $a$ by $1$ with weight $q^b V$, and a horizontal step raises $b$ by $1$ with weight $U$. By \eqref{eq:inv}, reinserting $\ell$ letters $\mathsf b$ at $(b,a)$ contributes $(zy^a x^b U)^\ell$. Summing over $\ell\ge0$ gives the resolvent
\begin{equation}\label{eq:resolv}
 (1-z y^a x^b U)^{-1}
\end{equation}
at each vertex, including the two ends. Let $\mathcal{P}_{M,L'}(z)$ be the path sum with endpoints $v,p$. Its coefficientwise limit $\mathcal P(z)$ as $M,L'\to\infty$ satisfies $[z^R]\mathcal P(z)=W_R=W_0 I_R[h]$ at the origin by \eqref{eq:word}.

\begin{figure}[tbp]
\centering
\begin{tikzpicture}[x=0.84cm,y=0.84cm,>=Stealth,font=\small]
 \foreach \side in {0,1}{
  \begin{scope}[xshift=\side*6.55cm]
   \draw[step=0.84cm,black!17,very thin] (0,0) grid (5,5);
   \draw[->] (0,0)--(5.45,0) node[right] {$b$};
   \draw[->] (0,0)--(0,5.45) node[above] {$a$};
   \foreach \n in {1,...,5}{
    \node[below,font=\footnotesize] at (\n,0) {$\n$};
    \node[left=3pt,font=\footnotesize] at (0,\n) {$\n$};
   }
   \node[below left,font=\footnotesize] at (0,0) {$0$};
   \draw[dashed,jhepblue] (0,4)--(4,0);
   \ifnum\side=0
    \draw[line width=1pt] (0,5)--(0,3)--(1,3)--(1,2)--(2,2)--(2,0)--(5,0);
    \draw[->,line width=1pt] (2,2)--(2,0.66);
    \node at (2.5,-0.95) {(a) Vacuum at $(2,2)$};
   \else
    \draw[line width=1pt] (0,5)--(0,0)--(5,0);
    \draw[->,line width=1pt] (0,3)--(0,1.6);
    \node at (2.5,-0.95) {(b) Excited state at $(0,1)$};
   \fi
   \draw[->,line width=1pt] (2,0)--(3.6,0);
   \foreach \j in {0,...,4}{\fill[jhepblue] (\j,4-\j) circle[radius=2.25pt];}
   \ifnum\side=0
    \draw[jhepblue,fill=white,line width=.9pt] (2,2) circle[radius=5pt];
    \fill[jhepblue] (2,2) circle[radius=2.3pt];
   \else
    \draw[jhepred,fill=white,line width=.9pt] (0,1) circle[radius=5pt];
    \fill[jhepred] (0,1) circle[radius=2.3pt];
   \fi
  \end{scope}
 }
\end{tikzpicture}
\caption{Two contributions to the pole $z=q^{-2}$ for a tube of charge $k=2$. The dashed line marks the vacuum poles at level $4$. At the circled vertices, $y^a x^b\lambda_T$ reduces to $y^2x^2$ in (a) and to $y\lambda_T=q^2$ in (b). No path can visit both vertices.}
\label{fig:annulus_path}
\end{figure}
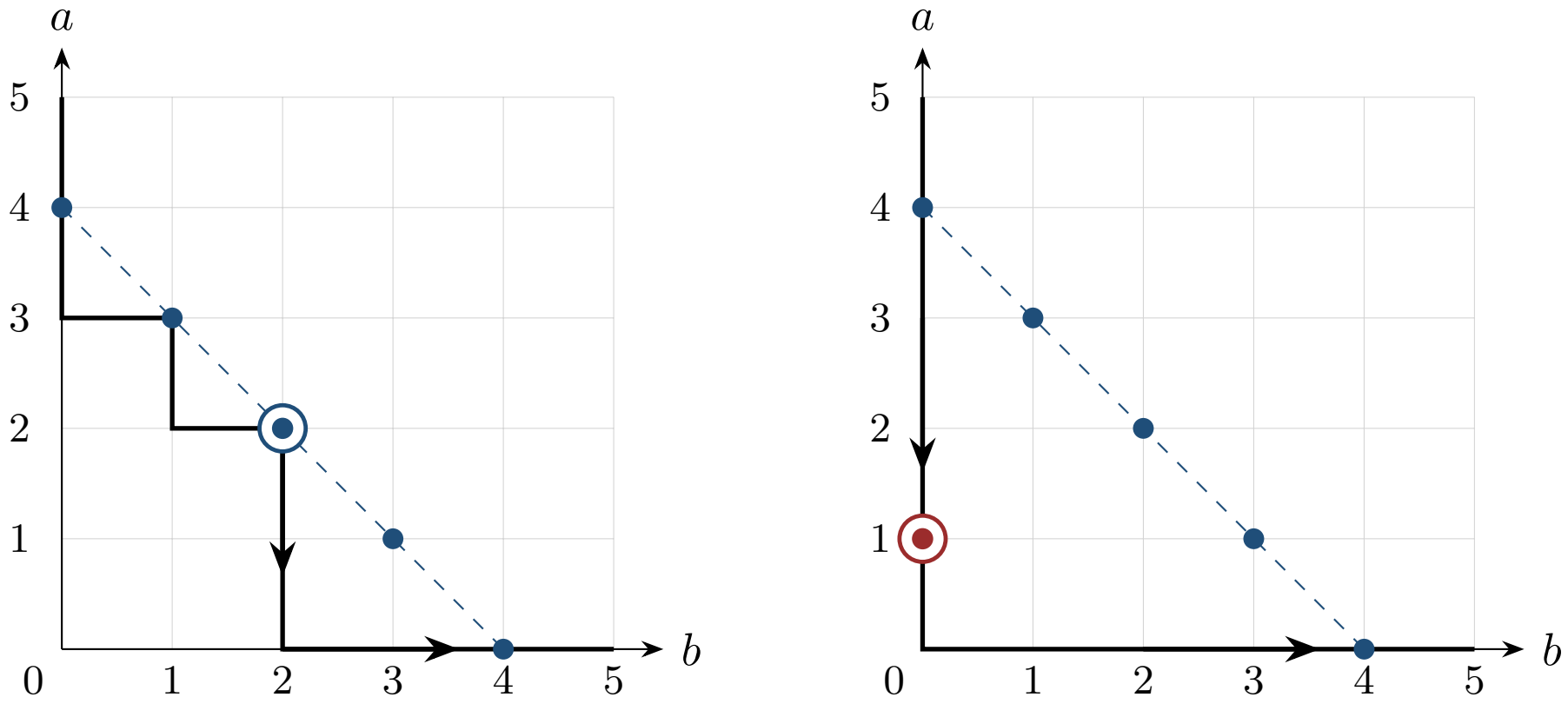

In state $T$ the pole is at $z=(y^a x^b\lambda_T)^{-1}$. As we move the contour for $[z^R]$ outwards, we encounter successive groups of poles scaling as $t^{-m}$, where $m=a+b+c_T$ is the level. To expand between successive levels, set $z=t^{-g}Z$ for an integer $g\ge0$, $d=m-g$ and $\omega=u^{b-a+s_T}w_T$. The annular expansion $\mathcal A_g$ acts by
\begin{equation}\label{eq:polar}
 \frac{1}{1-Zt^d\omega}\ \longmapsto\
 \begin{cases}
  \phantom{-}\sum_{\ell\ge0}(Zt^d\omega)^\ell,&d\ge0,\\[2pt]
  -\sum_{\ell<0}(Zt^d\omega)^\ell,&d<0 ,
 \end{cases}
\end{equation}
which is the Laurent expansion on $|z|=|t|^{-g+\gamma}$ with $0<\gamma<1$ for small $|t|$ and fixed generic angular variables. We define
\begin{equation}\label{eq:annulus}
 T_g(R)=t^{gR}[Z^R]\mathcal{A}_g\mathcal{P}(t^{-g}Z),\quad
 \mathcal{G}_m(R)=\frac{T_m(R)-T_{m+1}(R)}{W_\infty},\quad
 W_\infty=W_0 I_{\mathrm{st}}[h].
\end{equation}
The difference in \eqref{eq:annulus} picks up all poles at level $m$ together, including coincident poles. Since only vertical steps can reduce $s_T$, and then by at most one, a state that contributes must have $s_T\le a$ to return to the vacuum. For a single tube the excited state has $s_T=1$ and $c_T=2k-1$. Its first contribution is thus at $(b,a)=(0,1)$, at level $2k$ (Figure~\ref{fig:annulus_path}).

\paragraph{Leading order of the remainder.}
We will show that $T_g(R)/W_\infty$ is the remainder after summing the levels $m<g$. At fixed charges and generic angular variables we can bound its order in $t$ by counting powers along a path.
Every step leaving state $T$ brings a factor $\lambda_T$, since $V=WU$. Write $\mathsf h=g-a-b$ and $(\,\cdot\,)_+=\max(\,\cdot\,,0)$. For $d=c_T-\mathsf h<0$ the resolvent contributes at least $\mathsf h-c_T$ powers of $t$ from the $\ell=-1$ term of \eqref{eq:polar}. Including the step itself gives the lower bound
\begin{equation}\label{eq:cost}
 c_T+(\mathsf{h}-c_T)_+ +2b\,\mathbf{1}_{\mathrm{vertical}}
 \ \ge\ (\mathsf{h})_+ +2b\,\mathbf{1}_{\mathrm{vertical}}.
\end{equation}
Interchanging a horizontal step followed by a vertical one reduces $2b$ by $2$ and increases the intermediate vertex contribution by $(\mathsf h+1)_+-(\mathsf h-1)_+\le2$. The sum of the lower bounds in \eqref{eq:cost} is therefore minimized by taking all vertical steps first. For $M,L'\ge g$ this gives $\sum_{a=1}^g(g-a)+\sum_{b=0}^{g-1}(g-b)=g^2$, and the factor $t^{gR}$ in \eqref{eq:annulus} gives $\ord T_g(R)\ge g(g+R)$ for every integer $R$.

To see that only a finite part of the path contributes at each order in $t$, apply the same argument to the steps remaining after $(b,a)$. For $L'\ge g$ their minimum contribution to the right-hand side of \eqref{eq:cost} is
\begin{equation}\label{eq:cost2}
 \mathcal B_g(b,a)=2ab+\sum_{i=1}^a(g-b-i)_+
            +\frac{(g-b)_+((g-b)_++1)}{2} .
\end{equation}
In \eqref{eq:cost2} a vertical step is optimal. A horizontal step incurs an excess $(g-a-b)_++\mathcal B_g(b+1,a)-\mathcal B_g(b,a)$, equal to $2a$ for $b\ge g$ and to $2(a+b-g)+1$ for $b<g$ and $a+b\ge g$. Thus at precision $g^2+\Delta$ all steps outside the square $a,b\le g+\Delta+1$ are sorted, and only the constant term of each resolvent there contributes. The initial $V$'s preserve $v$ and the final $U$'s preserve $p$. Inside the square each additional negative power of $Z$ costs at least one power of $t$, so fixing $R$ bounds the total positive power as well. This proves finiteness at each order.

At $g=0$ every resolvent uses the positive branch of \eqref{eq:polar}, so $T_0(R)=W_R$ for all $R\in\bZ$ (including $W_R=0$ for $R<0$). The jump $T_0(R)-T_1(R)$ comes solely from the coefficient of the vacuum pole $(1-z)^{-1}$ at $(0,0)$ and is independent of $R$. Since $T_1(R)\to 0$ as $R\to\infty$, this coefficient equals $W_\infty$, proving $\mathcal{G}_0=1$. Telescoping \eqref{eq:annulus} then gives the expansion and the remainder bound for every integer $R$
\begin{equation}\label{eq:bound}
 \frac{I_R[h]}{I_{\mathrm{st}}[h]}=\sum_{m\ge0}\mathcal{G}_m(R),\qquad
 \ord\left(\frac{I_R[h]}{I_{\mathrm{st}}[h]}-\sum_{0\le m<g}\mathcal{G}_m(R)\right)
 \ge g(g+R)\qquad (g\ge0).
\end{equation}

\paragraph{Recurrence in the rank.}
An individual residue may have poles in $u$ or the holonomies $z_i$. To see why they cancel at each level, let $E_R f(R)=f(R+1)$. Multiply the finite path sum by the product of $1-zt^m u^{b-a+s_T}w_T$ over the vertices and states in \eqref{eq:recurrence} below. Each path visits a given vertex at most once, so the product cancels all level-$m$ poles in the rank fugacity $z$. The annular coefficients at $g=m$ and $g=m+1$ now coincide. After removing $t^{mR}$, multiplication by $1-zt^m\omega$ acts as $1-\omega E_R^{-1}$. Applying one forward shift per factor and using locality to take $M,L'\to\infty$, we obtain
\begin{equation}\label{eq:recurrence}
 \prod_{\substack{a,b\ge0,\ T\\a+b+c_T=m,\ s_T\le a}}
       \left(E_R-u^{b-a+s_T}w_T\right)\Big(t^{-mR}\mathcal{G}_m(R)\Big)=0,
\end{equation}
where repeated roots are allowed.

We prove Laurent polynomiality by induction on $m$, starting with $\mathcal G_0=1$. For fixed $d$ and sufficiently large $R$, the tail $T_{m+1}(R)/W_\infty$ starts above order $mR+d$. Subtracting the lower levels from $I_R[h]/I_{\mathrm{st}}[h]$ thus gives $[t^d]\,t^{-mR}\mathcal G_m(R)$ as a Laurent polynomial in $u$ and the $z_i$. The constant term of the operator in \eqref{eq:recurrence} is a Laurent unit, so we can run the recurrence backwards to all integer $R$. In particular we may set $u=1$ or let holonomies in an equal-charge block coincide after summing the level.

The same argument gives uniqueness. Consider expansions in which each level is a finite sum of terms $t^{mR}P(R)\omega^R$, with $P$ polynomial in $R$ and $\omega$ a nonzero angular phase. At each level $m$ assume a common lower bound on the radial orders after removing $t^{mR}$. Suppose also that the higher levels, divided by $t^{mR}$, vanish to any fixed radial precision as $R\to\infty$. At the first level where two expansions differ, each coefficient of their difference after division by $t^{mR}$ must then vanish for all sufficiently large $R$. An invertible recurrence of the form \eqref{eq:recurrence} makes it vanish for every $R$. When phases coincide, only the sum of the corresponding terms is determined, so we keep the sources independent whenever we need to distinguish these terms.

\paragraph{Sharpness of the bound.}
For $g\ge1$ and $R+2g-1\ge0$, the bound \eqref{eq:bound} is sharp at generic $u$, both before and after restoring the prefactors and applying \eqref{eq:E}. At order $t^{g(g+R)}$ the highest power of $u$ is $u^{g(R+2g-1)}$. Its coefficient is minus the number of primitive Dyck paths of semilength $g$ and height at most $2\min_i k_i$, with no height restriction for $r=0$. These paths rise and fall in unit steps and return to height zero only at the end. We derive the height restriction from $W_*^2=0$ in Appendix~\ref{ap:sharpness}.

For a single tube ($R=N-1$) the error after level $m^*=g-1$ therefore starts at order $t^{(m^*+1)(m^*+N)}$ whenever $N+2m^*\ge0$, which includes all physical ranks $N\ge1$. At $u=1$ the leading coefficient can vanish, as in the example in Appendix~\ref{ap:tests}.

The height bound $2\min_i k_i$ first becomes visible at $k=1$ and $g=3$. Of the two primitive Dyck paths of semilength $3$ ($\mathsf{UUDUDD}$ of height $2$ and $\mathsf{UUUDDD}$ of height $3$), only the former survives at $k=1$ (giving $-1$ at $u^{3(R+5)}$), whereas both survive for $k\ge2$ or $r=0$ (giving $-2$).

\section{Rank poles and the giant graviton expansion}\label{s:poles}

For a single tube the two eigenstates of the transfer matrix give rise to two families of poles. The vacuum reproduces the giant graviton integrals of \cite{ISZ}, while the excited state first contributes at total wrapping number $2k$. We evaluate both contributions before turning to concentric tubes in Section~\ref{s:stacks}.

\subsection{Two families of rank poles for a single tube}\label{s:single}

For a tube of charge $k$ we set $R=N-1$, $h_*=2k$, $D=\delta^+\delta^-$, and $d=D/y$. We write $D=t^{h_*}\sigma$ and separate the two families of poles before setting $\sigma$ to its physical value $1$. A diagonal change of basis in the companion matrices gives
\begin{equation}\label{eq:singleUV}
 U=\begin{pmatrix}1+d&-d\\1&0\end{pmatrix},\qquad
 V=\begin{pmatrix}1+dy^2&-dy\\y&0\end{pmatrix},\qquad
 v=\binom{1}{y},\qquad p=\frac{(1,-d)}{1-d}.
\end{equation}
The right eigenvectors of $U$ are $v_0=(1,1)^{\mathrm{t}}$ and $v_1=(d,1)^{\mathrm{t}}$, with dual rows $p_0=p$, $p_1=(-1,1)/(1-d)$ and eigenvalues $\lambda_0=1$, $\lambda_1=d$. In this eigenbasis $V=W\diag(1,d)$ with
\begin{equation}\label{eq:Wsingle}
 W=\frac{1}{1-d}
 \begin{pmatrix}
 1-2D+dy^2 &(1-y)(1-D)\\
 -(1-y)(1-D)&2y-1-dy^2
 \end{pmatrix}.
\end{equation}

Let $R_a(z)$ be the row vector obtained by summing paths from $(0,a)$ to the right end. Separating the two possible first steps gives
\begin{align}
 R_0(z)&=\frac{p}{\poch{z}{x}},\notag\\
 R_a(z)&=\big[q^a R_a(xz)U+R_{a-1}(z)V\big](1-zy^a U)^{-1},
                         \qquad a>0,\label{eq:R}\\
 r_{a,i}&=\left.(1-zy^a\lambda_i) R_a(z)v_i
           \right|_{z=(y^a\lambda_i)^{-1}},\label{eq:r}
\end{align}
with $r_{0,1}=0$. In \eqref{eq:r} we omit the indicated resolvent before evaluating at the pole. The factor $q^a$ in \eqref{eq:R} ensures convergence of the iteration. Define the normalized residues
\begin{equation}\label{eq:fg}
 F_a^y(D)=r_{a,0}/r_{0,0},\qquad
 G_a^y(D)=r_{a+1,1}/r_{1,1},
\end{equation}
so that $F_0^y=G_0^y=1$. Exchanging $x\leftrightarrow y$ at fixed $D$ gives $F_b^x,G_b^x$. At $D=q^k$ these are the functions in \eqref{eq:recipe}. For every integer $R$ we find the radial expansion
\begin{equation}\label{eq:double}
 \frac{I^{\mathrm{bare}}_{N,k}}{I_1 I_\infty\,\PE[AD]}
 =\sum_{a,b\ge0} q^{ab} y^{aR}x^{bR}
 \left(F_a^y F_b^x + D^R\,\mathcal{H}(D)\, G_a^y G_b^x\right).
\end{equation}
The first term comes from the vacuum at $(b,a)$ and has level $a+b$. The second comes from the excited state at $(b,a+1)$, where one of the $a+1$ vertical steps is needed to return to the vacuum. Its level is $a+b+2k$ and its coefficient is
\begin{equation}\label{eq:theta}
 \mathcal{H}(D)=-D(1-D)^2
   \frac{\poch{x}{x}^2\poch{y}{y}^2}{\theta(D;x)\theta(D;y)} .
\end{equation}
At $D=q^k$ the second term carries the weight $(y^{a+k}x^{b+k})^R$. For instance, at $k=2$ the excited state at $(0,1)$ in Figure~\ref{fig:annulus_path}(b) has $G_0^yG_0^x=1$ and weight $(y\lambda_1)^R=q^{2R}$, placing it in the $(2,2)$ sector.

\paragraph{Path splitting and factorization.}
For generic $\sigma$ and $u$ the poles $z=(y^a x^b\lambda_i)^{-1}$ are simple along each path. At $D=q^k$ the poles associated with $(b,a,1)$ and $(b+k,a+k-1,0)$ coincide. For $k>1$ a path cannot visit both vertices, since $a$ cannot increase, while for $k=1$ the intervening steps would all be horizontal and hence preserve the state. These are the only possible coincidences at generic $u$, so the poles on each path remain simple and all the rank dependence is in the classical weights.\footnote{Higher-order poles would give additional powers of $N$, as in the free bosonic multi-matrix models of \cite{BL}.}

For either sign of $R$, \eqref{eq:polar} gives the contribution of a simple pole $z=z_0$ as $z_0^{-R}$ times the path product with the corresponding resolvent omitted and all other factors evaluated at $z_0$. Splitting the path at $(b,a)$, we obtain the outgoing part by translating the one starting at $(0,a)$. This gives a factor $q^{ab}$ from the vertical steps and replaces $z$ by $x^b z$ in \eqref{eq:R}. For the incoming part ending at $(b,0)$, define
\begin{align}
 L_b(z)&=(1-zx^b U)^{-1}\big[U L_{b-1}(z)+q^b V L_b(yz)\big],
 \qquad L_{-1}=0,\qquad L_0(0)=v,\label{eq:L}\\
 l_{b,i}&=\left.(1-zx^b\lambda_i)p_i L_b(z)\right|_{z=(x^b\lambda_i)^{-1}}.\label{eq:l}
\end{align}
Translating the incoming part up by $a$ steps replaces $z$ by $y^a z$. Both parts omit the resolvent at the common vertex. The residue coefficient before division by $W_\infty$ is therefore
\begin{equation}\label{eq:factor}
 q^{ab}\, l_{b,i}\, r_{a,i}.
\end{equation}
After removal of the marked resolvent, the half-path limits converge uniformly on compact subsets of $0<|x|,|y|,|d|<1$ away from the remaining polar divisors. Repeated horizontal steps in \eqref{eq:R} and vertical steps in \eqref{eq:L} are suppressed by $q^a$ and $q^b$, respectively, for positive $a,b$. The $a=b=0$ tails reduce to the explicit evaluations $R_0$ and $L_0$ in Appendix~\ref{ap:singlebase}, and distant resolvents approach $1$ exponentially.

At level zero, $W_\infty=l_{0,0}r_{0,0}$. Symmetry of the original integral under $x\leftrightarrow y$, combined with the uniqueness criterion of Section~\ref{s:annuli} at generic $\sigma$ (where all phases at a given level are distinct), identifies
\begin{equation}\label{eq:xyid}
 \frac{l_{b,0}}{l_{0,0}}=F_b^x,\qquad
 q^b\frac{l_{b,1}}{l_{0,1}}=G_b^x.
\end{equation}
We first compare the coefficients of $D^R$ and then those with one wrapping index zero. Shifting $a\mapsto a+1$ in the second family (since $r_{0,1}=0$) supplies the factor $q^b$. Substituting \eqref{eq:xyid} into \eqref{eq:factor} yields \eqref{eq:double} with $\mathcal{H}(D)=l_{0,1}r_{1,1}/(l_{0,0}r_{0,0})$.

As derived in Appendix~\ref{ap:singlebase}, the sorting bound of Section~\ref{s:annuli} gives individual radial lower bounds
\begin{equation}\label{eq:singlebudget}
 \ord F_a^y\ge a^2,\qquad \ord G_a^y\ge a^2+2h_* a,
\end{equation}
and the $q$-binomial theorem and a basic Gauss sum give the four base residues in \eqref{eq:r11}--\eqref{eq:l01}, hence \eqref{eq:theta}. Together with \eqref{eq:Hexpand} below, these bounds show that each summand of \eqref{eq:double} at level $m$ starts at order $t^{m(m+R)}$ or higher.

\paragraph{The second family at threshold.}
At $D=t^{h_*}$ ($h_*=2k$), theta quasi-periodicity puts \eqref{eq:theta} into the radial form
\begin{equation}\label{eq:Hexpand}
 \frac{\mathcal{H}(t^{h_*})}{t^{h_*^2}}=
 \frac{u^{h_*}}{(1-u^{h_*})^2}(1-t^{h_*})^2\,
 \PE\left[(u^{h_*}+u^{-h_*}-2)
       \left(\frac{x}{1-x}+\frac{y}{1-y}\right)\right] ,
\end{equation}
which begins as $u^{h_*}/(1-u^{h_*})^2+t(u+u^{-1})+O(t^2)$. At level $2k$ the only contribution of the second family is $D^R\mathcal H(D)$.

If we sum only the first family in \eqref{eq:double} through level $m^*<2k$, the error starts at $t^{(m^*+1)(m^*+N)}$ for generic $u$ and $N+2m^*\ge0$, as in Section~\ref{s:annuli}.\footnote{See Tables~1 and~2 of \cite{ISZ}. For the entry $(N,m^*)=(-1,0)$, the remainder is $-1$ at leading order since $I_{-2}[h]=0$ and $\mathcal G_0=1$.} For $m^*\ge2k$ the leading error comes from $D^R\mathcal H(D)$, independently of the cutoff. Indeed, for $R+4k+1>0$ all terms of level $2k+1$ or above start at higher orders by \eqref{eq:singlebudget} and \eqref{eq:Hexpand}. The normalized remainder at generic $u$ is then
\[
 \frac{u^{2k}}{(1-u^{2k})^2}\,t^{2k(2k+R)}+O\big(t^{2k(2k+R)+1}\big) .
\]

For the $\U(3)$ example of \cite[eqs.~(72)--(73)]{ISZ} with magnetic charge $(2,0,0)$, the large-$N$ approximation has an error of order $t^3$. Including the levels $m=1,2,3$ in turn raises the order of the error to $t^8$, $t^{15}$, and $t^{24}$. Adding the four-giant terms of the first family leaves it at $t^{24}$. Restoring the large-$N$ prefactor in the contribution of the second family, we obtain
\begin{equation}\label{eq:73}
 (1-u^4)^2 I_1 I_\infty \PE[Aq^2]\,q^4\mathcal H(q^2)
 =u^4 t^{24}+(u^{-1}+u+u^7+u^9)t^{25}+O(t^{26}),
\end{equation}
in agreement with \cite[eq.~(73)]{ISZ}. The term $u^4/(1-u^4)^2$ cancels the double pole in the coefficient of $t^{24}$ from the first family. At $u=1$ the complete fourth level has leading coefficient $25-45=-20$ (Table~\ref{tab:N3k2_levels}), where $25$ is the source-free value at $R=2$. With both families included through level $4$, the remainder starts at $t^{35}$ for generic $u$.

\subsection{Giant graviton integrals and the rank-two obstruction}\label{ss:rank2}

At $D=q^k$ we can group the two families in \eqref{eq:double} by the original wrapping numbers. Writing $(i,j)$ for the summation indices of the second family, we have
\[
 q^{ij}y^{iR}x^{jR}D^R
   =q^{ab}y^{aR}x^{bR}\,q^{k^2-k(a+b)},\qquad
 (a,b)=(i+k,j+k).
\]
Removing the common factor $q^{ab}y^{aR}x^{bR}$ gives
\begin{equation}\label{eq:two-rank}
 \mathcal{C}_{ab}=F_a^y F_b^x
  +\mathbf{1}_{a,b\ge k}\,q^{k^2-k(a+b)}\mathcal{H}(q^k)\,
                      G_{a-k}^y G_{b-k}^x .
\end{equation}
The two outer products in \eqref{eq:two-rank} give a matrix of rank at most two. Its minor on $\{0,k\}$ is $q^{-k^2}\mathcal H(q^k)\ne0$ at generic fugacities. With the same classical and intersection weights, the uniqueness argument of Section~\ref{s:annuli} fixes $\mathcal C_{ab}$ for any expansion satisfying the tail condition there. A single product of $N$-independent contours, each chosen according to its own node rank, would instead give a matrix of rank one.

\paragraph{Giant graviton integrals for the first family.}
We identify $F_K^y(D)$ by comparison with the fixed-source expansion of \cite{AB}. A direct derivation for both families is given in Section~\ref{s:open}. For the $y$ giants we use the rank-$K$ Schur measure of \cite[eq.~(64)]{ISZ} with the Cartan factor $I_1^K$ included. We evaluate the measure at fugacities $(1/y,q)$ and nome $x$, with the insertion
\begin{equation}\label{eq:giant}
 \prod_{j=1}^K
 \frac{(1-y\sqrt{D/y}\,w_j)(1-y\sqrt{D/y}/w_j)}
      {(1-\sqrt{D/y}\,w_j)(1-\sqrt{D/y}/w_j)} .
\end{equation}
As in the giant graviton expansion without lines \cite{Im22,ELR}, the giant integral requires analytic continuation. It is defined initially on unit circles in $1<|y|<|x|^{-1}$ at small $|D|$, where charge balance removes square roots. The $x$-species integral exchanges $x\leftrightarrow y$.

To compare the two expansions at fixed D1-brane number $n$, we set $D=q^k\sigma$ and take the coefficient of $\sigma^n$ in the original integral before separating the rank poles. In fact, at fixed generic $x,y$ with $0<|x|,|y|<1$, the poles of $\mathcal H(D)$ at $D=x^j,y^j$ ($j\ge1$) accumulate at the origin, so that even $D^R\mathcal H(D)$ has no Taylor expansion there. In the $g=0$ expansion of \eqref{eq:polar}, on the other hand, each excited resolvent gives a monomial in $z$ at fixed order in $\sigma$,
\[
 [\sigma^\ell]\frac{1}{1-zy^a x^b\lambda_1}
   =(zy^{a-1}x^b q^k)^\ell .
\]
Since $W,v,p$ in the $U$ eigenbasis are regular at $\sigma=0$, the excited resolvents together contribute at most $n$ powers of $z$. Partial fractions on a finite path then leave the distinct vacuum poles and a polynomial of degree at most $n$, which drops out for $R>n$.

Under $z=t^{-g}Z$ each such power of $z$ lowers the radial degree by $g$. Expanding an excited resolvent at the origin also removes the contribution $(g-a-b-c_T)_+\le g$ from \eqref{eq:cost}, but the departure from that vertex carries another power of $\sigma$ through $\lambda_1$. The total loss is thus bounded by $gn$, leaving a lower bound $g^2+g(R-n)$ on the order of the tail. This suffices for the finiteness argument of Section~\ref{s:annuli}, and each vacuum pole coefficient is the $\sigma$-expansion of the vacuum term in \eqref{eq:factor}.

At the same order in $\sigma$, Theorem~2 of \cite{AB} gives the large-$N$ factor \eqref{eq:stable} and the insertion \eqref{eq:giant} together with its $x$-counterpart, since $A(1-q)/(1-x)=1-y$ (see also \cite{Huang,ImF1,ISY}). The sum over wrapping numbers is locally finite for $R\ge0$. For large $R$ the levels $a+b$ separate, and within each level the phases $u^{b-a}$ are distinct. By the uniqueness argument of Section~\ref{s:annuli} we may therefore compare the two expansions term by term.

Taking $a=K$, $b=0$ shows that $F_K^y(D)$ and the giant integral have the same Taylor series at the origin. By \eqref{eq:R} and Appendix~\ref{ap:germproof}, respectively, both sides admit meromorphic continuation in $D$ at fixed nome $x$, giving the equality at $D=q^k$ for generic $u$.

\subsection{The D1-brane sum at fixed wrapping numbers}\label{ss:loss}

For $K$ giants of one species, the shift $2k-K$ was derived in \cite[Sec.~4.3]{AB} for $K=1,2$ and checked numerically for $K=3$ and up to four D1-branes. Expanding $F_K^y(D)$ first in $D$ and then in $t$, we find for arbitrary $K\ge1$ and D1-brane number $n\ge1$
\begin{equation}\label{eq:loss}
 [D^n]F_K^y(D)=
 -\frac{u^{-K(2K-1)+Kn}}{1-u^{2K}}\, t^{K^2-Kn}
 + O(t^{K^2-Kn+1}) .
\end{equation}
For $K=1$, iterating \eqref{eq:R} and summing via the $q$-binomial theorem as in \eqref{eq:r11} gives
\begin{equation}\label{eq:F1closed}
 F_1^y(D)=\frac{1-2D+Dy}{1-D/y}\,
 \frac{\poch{x}{x}^2}{\poch{q}{x}\poch{1/y}{x}} ,
\end{equation}
which verifies \eqref{eq:loss} immediately.

For $K\ge2$, substitute $D=t^K s$ and evaluate $r_{K,0}$ at its pole $z=y^{-K}$. After $i$ vertical and $j$ horizontal steps (corresponding to lattice vertex $(b,a)=(j,K-i)$), the power of $t$ in $zy^{K-i}x^j\lambda_\rho$ is $j-i+(K-1)\rho$ for $\rho=0,1$. Including the departure, the cost is at least $(i-j)_++2j\,\mathbf{1}_{\mathrm{vertical}}$ by \eqref{eq:cost}, with the initial resolvent omitted. At minimal cost $K^2$, the path is a Dyck path from $(b,a)=(0,K)$ to $(K,0)$ followed by horizontal steps.

At this order the excited state $\rho=1$ requires $i-j\ge K-1$, and we need $i<K$ to return to the vacuum. This leaves only $i=K-1$, $j=0$, i.e.\ $(b,a)=(0,1)$. A horizontal step would preserve the excited state but lower $i-j$ to $K-2$. The last vertical step must therefore follow immediately, so all $K$ vertical steps come first. Because $d=t^{K-1}us$, all other leading weights are independent of $s$. The leading vacuum weight of this path is
\begin{equation}\label{eq:leadpath}
 -\frac{u^{-K(2K-1)}}{1-u^{2K}},
\end{equation}
where each of the $2K-1$ interior vacuum resolvents contributes a factor $-u^{-(i+j)}$ and the resolvent at $(K,0)$ gives the denominator. At $(b,a)=(0,1)$ the leading vacuum resolvent is $-t^{K-1}u^{-(K-1)}$. Using \eqref{eq:Wsingle} in the $U$ eigenbasis, we find the relative weight of the excited excursion,
\[
 \frac{V_{01}(1-su^K)^{-1}V_{10}}{-t^{K-1}u^{-(K-1)}}
 \ \xrightarrow{t\to0}\,
 \frac{su^K}{1-su^K}.
\]
Every excited vertex satisfies $i-j\le K-1$, so each term is regular at $s=0$. Since $r_{0,0}=1+O(t)$, extracting $[s^n]$ from the product of \eqref{eq:leadpath} and this limiting ratio gives \eqref{eq:loss} for $n\ge1$.

Restoring $D^n=q^{kn}$ and the classical weight $y^{KR}$ gives the leading power $K^2+KR+n(2k-K)$ of $t$. For $K<2k$ only finitely many D1-brane numbers contribute at a given order, whereas for $K>2k$ the leading power decreases without bound as $n$ increases. At fixed $n$, a cutoff at $2k$ giants can spoil cancellations with higher wrapping numbers at the same order in $t$ \cite[Sec.~4.3]{AB}.

At $K=m=2k$ all $n\ge1$ contribute at the same order. Write $w=u^m$ and $\nu=R+2m-1$. Multiplying the relative weight of the excitation by \eqref{eq:leadpath} and including the phase $u^{-mR}$ from $y^{mR}$, we obtain
\[
 [t^{m(m+R)}]\Big[y^{mR}\big(F_m^y(t^m s)-F_m^y(0)\big)\Big]
 =-\frac{w^{-\nu}}{1-w^2}\,\frac{sw}{1-sw}.
\]
The $x$-species contribution follows by $w\mapsto w^{-1}$. At this order the two sums over $n$ are geometric, with ratios $sw$ and $s/w$. For $s=1$ they converge on opposite sides of $|u|=1$. Following Section~\ref{ss:rank2}, we continue the two sums separately to $D=q^k$ by setting $s=1$ in the rational functions, which are regular there for generic $u$.

For $N=k=1$ the summands agree with \cite[eq.~(4.10)]{AB} upon identifying their $(t,u)$ with $(x,y)$. At order $t^4$ the sum of the two continuations contains a term $-u^2/(1-u^2)^2$, cancelled by $[t^4]\mathcal H(q)$ from the mixed sector $(1,1)$. In this sector both Taylor series converge absolutely at $D=q$ by \eqref{eq:F1closed}, since $|q|<\min(|x|,|y|)$. Nevertheless, \eqref{eq:two-rank} gives
\[
 F_1^y(q)F_1^x(q)-\mathcal C_{11}=-q^{-1}\mathcal H(q).
\]

For general $k$, the shifts in the two factors of a mixed sector are $2k-a$ and $2k-b$. At $(a,b)=(k,k)$ both equal $k$, and the correction to the product of the two sums is $q^{-k^2}\mathcal H(q^k)$.

To isolate the effect of the tube at $m=2k$, we subtract the source-free level $\mathcal G_m^{(0)}(R)$ of $I_R[1]/I_\infty$ at the same neutral rank $R\ge0$. Since both shifts are positive for $a+b=m$ with $a,b>0$, only the pure sectors $(m,0)$ and $(0,m)$ contribute to the leading difference from the first family. Adding the second family contribution from \eqref{eq:Hexpand}, we find
\begin{equation}\label{eq:threshold}
 [t^{m(m+R)}]\big(\mathcal G_m(R)-\mathcal G_m^{(0)}(R)\big)
 =-\frac{w^{1-\nu}+w^{\nu+2}}{(1-w)(1-w^2)}
   +\frac{w}{(1-w)^2}
 =-\sum_{\substack{i,j\ge0\\i+j<\nu}} w^{j-i}.
\end{equation}
The term $w/(1-w)^2$ comes from the mixed sector $(k,k)$ and cancels the double pole of the two pure sectors at $w=1$. Since the finite sum extends only to $u^{\pm m(\nu-1)}$, the coefficients of $u^{\pm m\nu}$ are unchanged by the tube.

\subsection{Concentric tubes and the first threshold}\label{s:stacks}

For a concentric stack of $r$ tubular D3-branes with charges $k_1\ge\cdots\ge k_r\ge1$ (possibly repeated), the transfer matrix has dimension $\binom{2r}{r}$, with color holonomies $z_i$ kept distinct until the outer integral \eqref{eq:E}. In the $U$ eigenbasis of Section~\ref{s:transfer}, the recursions \eqref{eq:R}--\eqref{eq:r} and \eqref{eq:L}--\eqref{eq:l} hold unchanged with the basis vectors of each wedge state $T=(I,J)$ replacing $v_i, p_i$. Setting
\begin{equation}\label{eq:DThT}
 D_T=y^{s_T}\lambda_T=
 \prod_{i\in I}\delta_i^+\prod_{j\in J}\delta_j^-,
 \qquad h_T=\sum_{i\in I}k_i+\sum_{j\in J}k_j ,
\end{equation}
we obtain the following expansion at fixed holonomies,
\begin{equation}\label{eq:stack}
 \frac{I_R[h]}{I_{\mathrm{st}}[h]}=
 \frac{1}{l_{0,0}r_{0,0}}
 \sum_T\sum_{a,b\ge0}q^{(a+s_T)b}
   (y^a x^b D_T)^R\, l_{b,T}\,r_{a+s_T,T}.
\end{equation}
Since $h_T=c_T+s_T$, a term with $a+s_T$ remaining vertical steps has level $a+b+h_T$. We sum all terms at a given level before restoring $I_{\mathrm{st}}[h]$ and applying $\mathcal E_{\mathbf k}$. Equivalently, we may compute the level directly from \eqref{eq:annulus}.

As in the single-tube case, the poles on a given path are simple for generic $u$ and distinct holonomies. Between two vertices separated by $i$ vertical and $j$ horizontal steps, the exponent of $u$ increases by $i+j+s_{T'}-s_T\ge j$. Equality of the exponents requires $j=0$ and every vertical step to replace a small root by a large one. Then both $a$ and $c_T$ strictly decrease, so the radial orders differ. We can therefore split the path at the pole as in Section~\ref{s:single}, with $a+s_T$ vertical steps remaining, even for coincident charges.

Under a common rescaling of the sources by $\epsilon$, the factor $\lambda_T$ supplies at least two powers of $\epsilon$ for each departure from a nonvacuum state and for each power of $z$ in the expansion of its resolvent at $z=0$. The argument of Section~\ref{ss:rank2} thus identifies the $T=0$ sector with the meromorphically continued giant graviton integrals in \cite[eq.~(82)]{ISZ}. To apply the argument of Appendix~\ref{ap:germproof}, we separate the zero Fourier mode of the endpoint product and use partial fractions in the holonomy. The positive and negative modes are then finite sums of geometric sequences with bases $\delta_i^\pm/\sqrt{y}$ at the $y$ node.

\paragraph{The first nonvacuum poles.}
The first nonvacuum states in \eqref{eq:stack} occur at $h_*=2k_*$, where $k_*=\min_i k_i$. Since $h_T$ is a sum of charges, the differences $|k_i-k_j|$ that enter the outer measure \eqref{eq:E} give no independent threshold. Only the states $I=\{i\}$, $J=\{j\}$ with $i,j$ in the minimal charge block $S_*$ contribute to the new family at this level. We write $p_*=|S_*|$, $\mathbf z_*=(z_i)_{i\in S_*}$, $U_0=u^{h_*}$, and $w_{ij}=z_j/z_i$.

With $m=h_*$ and $z=t^{-m}Z$, the state $(\{i\},\{j\})$ gives a pole at $Z=w_{ij}^{-1}$. To evaluate its residue to leading order, we need only consider paths of minimum radial order. By \eqref{eq:cost} and Appendix~\ref{ap:sharpness}, a nonvacuum vertex $(b',a')$ on such a path must satisfy
\[
 1\le s_T\le a',\qquad m-1\le c_T\le m-a'-b' .
\]
Thus the only possible excitation is at $(b',a')=(0,1)$, as in Figure~\ref{fig:annulus_path}(b). A horizontal step would carry it to $(1,1)$, violating the bound. The path must take all $m$ vertical steps before the $m$ horizontal steps inside the square.

At $(0,1)$ the resolvent is $(1-Zw_{ij})^{-1}$, so taking its residue leaves the radial order unchanged. The two transitions give $-l_i r_j$ by \eqref{eq:W} and \eqref{eq:b-limit}. The $2m-2$ other interior resolvents give $Z^{-(2m-2)}u^{-1}$ and the step from $(0,1)$ gives $u w_{ij}$. Including the endpoint factors $(1-Z/U_0)^{-1}$ and $(1-ZU_0)^{-1}$, setting $Z=w_{ij}^{-1}$ and multiplying by $w_{ij}^R$, we obtain the nonvacuum contribution to $[t^{m(m+R)}]\big(I_R[h]/I_{\mathrm{st}}[h]\big)$,
\begin{equation}\label{eq:multiwall}
 -\sum_{i,j\in S_*} l_i r_j\,
    \frac{w_{ij}^{R+2h_*+1}}{(w_{ij}-U_0)(w_{ij}-U_0^{-1})}.
\end{equation}
For $|U_0|>1$ each summand is $l_i r_j\sum_{a,b\ge0} U_0^{-1-a-b} w_{ij}^{R+2h_*+a-b}$. Putting $L=R+2h_*+a-b$ and taking partial fractions gives
\[
 \sum_{j\in S_*} r_j z_j^L =
 \begin{cases}
   h_L(\mathbf z_*), & L\ge0,\\
   0, & -p_*<L<0,\\
   (-1)^{p_*-1}\big(\prod_{j\in S_*}z_j\big)^{-1}h_{-L-p_*}(\mathbf z_*^{-1}),
      & L\le-p_*,
 \end{cases}
\]
where $h_L$ is the complete homogeneous symmetric polynomial. The $i$-sum gives the same character with inverted holonomies. Their Haar pairing is therefore $1$ outside the gap $-p_*<L<0$ and $0$ inside it. Applying the leading outer Weyl integral \eqref{eq:E} to \eqref{eq:multiwall} gives
\begin{equation}\label{eq:multiwallint}
 \frac{U_0}{(1-U_0)^2}
 -\frac{\sum_{\ell=1}^{p_*-1} U_0^{-1-|R+2h_*+\ell|}}{1-U_0^{-2}}.
\end{equation}
For $p_*=1$ we recover the single-tube result. Increasing $p_*$ changes only the simple pole at $U_0=1$, leaving the double pole intact. For $|U_0|<1$ the same Haar contour gives \eqref{eq:multiwallint} with $U_0$ replaced by $U_0^{-1}$, by the inversion symmetry of \eqref{eq:multiwall}.

\paragraph{The complete level.}
When we include the vacuum poles, the leading Weyl projection is independent of both the chamber and $p_*$. Fix $R=N-r\ge0$ and put $\nu=R+2m-1$. Subtracting the source-free level at the same neutral rank as in \eqref{eq:threshold}, we find
\begin{align}
 \Delta_m(R)&\equiv [t^{m(m+R)}]\big(\mathcal G_m(R)-\mathcal G_m^{(0)}(R)\big)\notag\\
 &=-\!\sum_{\substack{a,b\ge0\\a+b<\nu}}
 U_0^{b-a}\,h_{\nu-a-b}(\mathbf z_*)h_{\nu-a-b}(\mathbf z_*^{-1}).
 \label{eq:completewall}
\end{align}
Let $\mathcal E_{\mathbf k}^{(0)}$ denote the constant term in $t$ of the outer integral \eqref{eq:E} acting on $t$-independent polynomials. Then
\begin{equation}\label{eq:projectedwall}
 \mathcal E_{\mathbf k}^{(0)}[\Delta_m(R)]
 =-\!\sum_{\substack{a,b\ge0\\a+b<\nu}} U_0^{b-a},
 \qquad
 \left.\mathcal E_{\mathbf k}^{(0)}[\Delta_m(R)]\right|_{u=1}
 =-\binom{R+2m}{2}.
\end{equation}

Indeed, $T_{m+1}$ starts at higher order by \eqref{eq:bound}, and $W_\infty=W_0 I_{\mathrm{st}}[h]=1+O(t)$. At minimum order every path that stays in the vacuum has its source-free weight by \eqref{eq:nil}. Subtracting $\mathcal G_m^{(0)}$ therefore leaves precisely the path through the excited vertex $(0,1)$ found above.

For the complete level we retain the factor $(1-Zw_{ij})^{-1}$ at this vertex and extract $[Z^R]$ together with the two endpoint factors. The power $Z^{-(2m-2)}$ from the other vertices shifts the required degree to $R+2m-2=\nu-1$. Thus
\[
 \Delta_m(R)=-\sum_{i,j\in S_*}l_i r_j\,[Z^{\nu-1}]
 \frac{w_{ij}}{(1-Z/U_0)(1-ZU_0)(1-Zw_{ij})}.
\]
Taking powers $a,b$ from the two endpoint factors leaves $w_{ij}^{\nu-a-b}$ with $\nu-a-b\ge1$, so only the positive powers in the character formula following \eqref{eq:multiwall} enter the sum over $i,j$. This gives \eqref{eq:completewall}. To leading order \eqref{eq:E} reduces to normalized Haar integration over each equal-charge block. Each symmetric power in the minimal block pairs with its dual to give $1$, while the integrand on the other blocks is constant, proving \eqref{eq:projectedwall}.

For example, at $R=1$ and $m=4$ the coefficient of $u^{28}$ in $\Delta_4$ is $-1$ for a single tube of charge $2$ and $-2-z_1/z_2-z_2/z_1$ for two such tubes. The latter integrates to $-1$ with the $\U(2)$ Haar measure. At $u=1$ the projected difference is $-36$ in both cases. Adding the source-free contribution $9$ gives $-27$ for the coefficient of $t^{20}$ in level $4$.

\section{Worldvolume giant integrals and correlated contours}\label{s:contours}

We now express the residues in \eqref{eq:stack} as worldvolume integrals on the two giant graviton nodes. The sets $I,J$ labelling a state of the transfer matrix specify which endpoint factors are modified. For a single tube a joint residue of the original integrand modifies both endpoints. In a stack the same construction applies to every color in $I\cap J$.

\subsection{Giant integrals with modified endpoints}\label{s:open}

We first treat the sources $\delta_i^+$ and $\delta_j^-$ as independent and impose $\delta_i^+\delta_i^-=q^{k_i}$ later. Write $D_{ij}=\delta_i^+\delta_j^-$, $\alpha_i=\delta_i^+/y$, $\beta_j=\delta_j^-$, and $Y=1/y$. For $T=(I,J)$ and $s=|I|=|J|$ we have $D_T=\prod_{i\in I}\delta_i^+\prod_{j\in J}\delta_j^-$ and $\lambda_T=Y^s D_T$. At the $y$ node the two endpoint factors are
\begin{align}
 B_0(w)&=\frac{1-yw}{1-w},\notag\\
 B_1(w)&=B_0(w)\frac{\theta(w;x)}{\theta(1/(yw);x)}
 =-yw\,\frac{\poch{xw}{x}\poch{x/w}{x}}
               {\poch{xyw}{x}\poch{x/(yw)}{x}} . \label{eq:endflip}
\end{align}
Let $\mathcal F^y_{a,T}$ be the rank-$a$ Schur integral at fugacities $(1/y,q)$ and nome $x$, including the Cartan factors, with $\mathcal F^y_{0,T}=1$. For each eigenvalue $v$ we replace $B_0$ by $B_1$ at the endpoints selected by $I$ and $J$, giving the insertion
\begin{equation}\label{eq:flipint}
 \mathcal{S}_T(v)=
  \prod_{i=1}^r B_{\mathbf{1}_{i\in I}}(\alpha_i/v)
  \prod_{j=1}^r B_{\mathbf{1}_{j\in J}}(\beta_j v) .
\end{equation}
The integral $\mathcal{F}^y_{a,T}$ is defined initially on unit circles in the nonempty open chamber
\begin{equation}\label{eq:flipch}
 0<|x|<|Y|<1,\qquad |\alpha_i|,|\beta_j|<1,
 \qquad |Y|<\min_T |\lambda_T|,
\end{equation}
and continued meromorphically. Exchanging $x\leftrightarrow y$ at fixed sources gives the $x$-node integral $\mathcal F^x_{b,T}$. For a single tube, rescaling $v_{\mathrm{old}}=\alpha_1 v$ gives the insertion $B_s(1/v)B_s(Dv/y)$ with $D=\delta_1^+\delta_1^-$. The choices $s=0,1$ give $F_a^y(D)$ and $G_a^y(D)$, respectively. For $s=0$ a further rescaling gives \eqref{eq:giant}.

The initial domains for the two nodes are disjoint. Moreover, for $T=(\{i\},\{i\})$ the physical value $|\lambda_T|=|\alpha_i\beta_i|=|Y||q|^{k_i}$ is smaller than $|Y|$, contrary to \eqref{eq:flipch}. We therefore use independent sources and continue the two integrals separately by the transfer recursions.

Introduce the inversion-invariant theta ratio and rational endpoint weights
\begin{align}
 \mathcal{T}(w)&=\frac{\theta(w;x)\theta(w;y)}
                    {w\poch{x}{x}^2\poch{y}{y}^2},
 &\mathcal{T}(1/w)&=\mathcal{T}(w),\label{eq:Tfunc}\\
 \mathsf{L}_i&=\frac{\prod_l(1-D_{il})}{\prod_{m\ne i}(1-\delta_m^+/\delta_i^+)},
 &\mathsf{R}_j&=\frac{\prod_l(1-D_{lj})}{\prod_{m\ne j}(1-\delta_m^-/\delta_j^-)} ,\label{eq:LRweights}
\end{align}
and form the rank-independent prefactor
\begin{equation}\label{eq:HT}
 \mathcal{H}_T=(-1)^s
 \prod_{i\in I}\mathsf{L}_i\prod_{j\in J}\mathsf{R}_j\,
 \frac{\displaystyle\prod_{i<i'\in I}\mathcal{T}(\delta_{i'}^+/\delta_i^+)
       \prod_{j<j'\in J}\mathcal{T}(\delta_{j'}^-/\delta_j^-)}
      {\displaystyle\prod_{i\in I,\,j\in J}\mathcal{T}(D_{ij})}.
\end{equation}
For the vacuum $\mathcal H_0=1$, and for the excited state of a single tube $\mathcal H_{(\{1\},\{1\})}=\mathcal H(D)$ of \eqref{eq:theta}. In terms of the giant integrals, \eqref{eq:stack} becomes
\begin{equation}\label{eq:closedstack}
 \frac{I_R[h]}{I_{\mathrm{st}}[h]}
   =\sum_{\substack{T=(I,J)\\ |I|=|J|}}
       D_T^R\,\mathcal{H}_T
       \sum_{a,b\ge0} q^{ab}y^{aR}x^{bR}
                   \mathcal{F}^y_{a,T}\mathcal{F}^x_{b,T} ,
\end{equation}
at total level $a+b+h_T$. For equal charges the apparent Weyl poles cancel in the sum at fixed $s,a,b$ (Appendix~\ref{ap:grass}).

The free-fermion representation of the outgoing residue $r_{a+s,T}$ involves the bordered Toeplitz minor \eqref{eq:openwick}. In the elliptic Cauchy determinant each integration variable interacts with $s$ fixed row arguments $\beta_j^{-1}$ and $s$ fixed column arguments $\alpha_i$. These interactions replace the corresponding $B_0$ factors by $B_1$, giving $r_{a+s,T}/r_{s,T}=\mathcal F^y_{a,T}$. On the incoming side $q^{sb}l_{b,T}/l_{0,T}=\mathcal F^x_{b,T}$, so the factor $q^{(a+s)b}$ in \eqref{eq:stack} reduces to $q^{ab}$. The two base residues give $\mathcal H_T=l_{0,T}r_{s,T}/(l_{0,0}r_{0,0})$. We derive these identities in Appendix~\ref{ap:open}.

\subsection{The joint residue in the original giant integrals}\label{s:pin}

For a single tube the second family can be obtained by changing the integration cycle while keeping the original integrand. For a stack, a joint residue adds one color $i\notin I\cup J$ to both $I$ and $J$. Removing all common colors leaves the disjoint pair $(I\setminus J,J\setminus I)$.

Set $X=1/x$ alongside $Y=1/y$, and denote each summand of \eqref{eq:closedstack} by
\begin{equation}\label{eq:Jdef}
 \mathcal{J}_{ab,T}=
    (y^a x^b D_T)^R q^{ab}\mathcal{H}_T
                  \mathcal{F}^y_{a,T}\mathcal{F}^x_{b,T}.
\end{equation}
Inside a residue operation, $\mathcal{J}_{a',b',T}$ denotes the full integrand including the measure. Pick a color $i\notin I\cup J$, set $k=k_i$, and impose $\delta_i^+\delta_i^-=q^k$. We denote the joint residue for color $i$ by $\Res_i$. It vanishes if either input rank $a'$ or $b'$ is smaller than $k$. For $a'=a+k$ and $b'=b+k$ ($a,b\ge0$), take the two ordered chains of $k$ logarithmic residues
\begin{equation}\label{eq:bothpins}
 \begin{array}{c|llll}
     y:\ v &\delta_i^+/y & (\delta_i^+/y)Y &\cdots &(\delta_i^+/y)Y^{k-1}\\[2pt]
     x:\ v^{-1} &\delta_i^- & \delta_i^- X &\cdots & \delta_i^- X^{k-1}.
 \end{array}
\end{equation}
In the second row we first invert all $x$-node eigenvalues and use the positive constant-term orientation in $v^{-1}$. The two chains start at opposite endpoints of \eqref{eq:flipint}, the pole of $B_0(\alpha_i/v)$ at the $y$ node and that of $B_0(\delta_i^- v)$ at the $x$ node, with $x$ and $y$ exchanged in the latter $B_0$. Each subsequent residue is at the pair pole exposed by the preceding eigenvalue. We use the representatives in \eqref{eq:bothpins} without summing over nome translates (see Section~\ref{ss:corner} for an equivalent choice). Summing over ordered choices of $k$ distinct eigenvalues at each node leaves the Weyl factor for the remaining eigenvalues.

At generic fugacities the joint residue satisfies
\begin{equation}\label{eq:pinstep}
       \Res_i\,\mathcal{J}_{a+k,b+k,T}
                    =-\mathcal{J}_{ab,(I\cup\{i\},\,J\cup\{i\})} ,
\end{equation}
which rewrites \eqref{eq:closedstack} as
\begin{equation}\label{eq:jointall}
 \frac{I_R[h]}{I_{\mathrm{st}}[h]}
   =\sum_{\substack{|I|=|J|\\ I\cap J=\varnothing}}
       \sum_{a',b'\ge0}
       \prod_{i\notin I\cup J}(1-\Res_i)\,
                      \mathcal{J}_{a',b',(I,J)} .
\end{equation}
Expanding the product over distinct colors preserves the level $a'+b'+h_{(I,J)}$ term by term. In particular, the single-tube expansion acts simply by $1-\Res_1$ on the unmodified integrands of \cite{ISZ}.

Each term in \eqref{eq:jointall} is a product of two separately continued integrals. At each node we take small circles around the specified poles and unit circles for the remaining eigenvalues, whose insertions are again of the form \eqref{eq:flipint}.

At the $y$ node, \eqref{eq:endflip} keeps the unit circles free of poles throughout the connected domain
\[
 0<|x|<|Y|<1,\qquad |xY|<|\alpha_j|,|\beta_j|<1\quad\text{for all }j .
\]
This domain overlaps \eqref{eq:flipch} and admits the physical specialization $\alpha_j\beta_j=Yq^{k_j}$. For example, choose generic phases subject to this relation and set $|\alpha_j|=|\beta_j|=(|Y||q|^{k_j})^{1/2}$. As $|x|$ approaches $|Y|$ from below at fixed $|Y|$, both moduli tend to $|Y|^{1/2}$, strictly between $|Y|^2$ and $1$. The analogous domain for the other node follows by exchanging $x$ and $y$. The identities derived in these domains extend by meromorphic continuation.

\paragraph{Interaction with the pinned eigenvalues.}
At the $y$ node, the pair density and Cartan factor are
\begin{equation}\label{eq:PyCy}
 P_y(\zeta)=Y^{-1}\frac{\theta(\zeta;x)^2}{\theta(Y\zeta;x)\theta(\zeta/Y;x)},
 \qquad C_y=\frac{\poch{x}{x}^2}{\theta(Y;x)} .
\end{equation}
Set $D=q^k$, $\alpha=\delta_i^+/y$, and $\zeta=v/\alpha$. Using $\theta(p^n w;p)=(-w)^{-n}p^{-\binom n2}\theta(w;p)$, the interaction of a remaining eigenvalue $v$ with the $y$-node chain \eqref{eq:bothpins} telescopes to
\begin{equation}\label{eq:pinfree}
 \prod_{n=0}^{k-1}P_y(\zeta/Y^n)
 =y^k\frac{\theta(\zeta;x)\theta(Yy^k \zeta;x)}
                 {\theta(Y\zeta;x)\theta(y^k \zeta;x)}
 =q^{-k}\frac{B_1(1/\zeta)B_1(YD\zeta)}{B_0(1/\zeta)B_0(YD\zeta)} .
\end{equation}
The $x$-node chain gives the exchanged ratio with $\delta_i^+\leftrightarrow\delta_i^-$ due to the variable inversion, supplying the modified integrands and the factor $q^{-k(a+b)}$.

Consider first the factors involving only color $i$. Denote by $\operatorname{res} P_y(Y)$ the value of $(1-Y/\zeta)P_y(\zeta)$ at $\zeta=Y$. Each neighboring pair contributes $-Y^{-1}\theta(Y;x)^2/(\theta(Y^2;x)\poch{x}{x}^2)$, while the remaining pair factors telescope. Including the two $B_0$ factors at each site and the initial residue gives the following contribution from the $y$-node chain,
\begin{align}
 R_{k,y}
 &=C_y^k\,\big(\operatorname{res} P_y(Y)\big)^{k-1}
   \prod_{d=2}^{k-1}P_y(Y^d)^{k-d}\,
   \frac{(1-y^k)(1-D)}{1-Y^k D}
 \notag\\
 &=(-1)^{k-1}Y^{-\binom k2}
     \frac{\poch{x}{x}^2}{\theta(Y^k;x)}\,
                   \frac{(1-y^k)(1-D)}{1-x^k}
 =q^{-\binom k2}\frac{\poch{x}{x}^2}{\theta(D;x)}\,
                   \frac{(1-y^k)(1-D)}{1-x^k} .
 \label{eq:pinweight}
\end{align}
Together with the intersection weight $q^{k^2}$ between the two chains, both nodes combine to
\begin{equation}\label{eq:pinseed}
 q^{k^2} R_{k,y}R_{k,x}=-\mathcal{H}(q^k).
\end{equation}

For a spectator color $j\ne i$, write $z=\delta_j^+/\delta_i^+$ and $w=\delta_j^-/\delta_i^-$. Evaluating the two unmodified endpoints of color $j$ along the two chains gives
\begin{equation}\label{eq:pinspect}
 \frac{1-y^k z}{1-z}\frac{1-D_{ij}}{1-x^k w}\cdot
 \frac{1-x^k w}{1-w}\frac{1-D_{ji}}{1-y^k z}
 =\frac{(1-D_{ij})(1-D_{ji})}{(1-z)(1-w)} ,
\end{equation}
which explains why the two chains in \eqref{eq:bothpins} start at opposite endpoints. If $j\in I$, the ratio $U_y(v)=B_1(v)/B_0(v)=-yv\,\theta(v;x)/\theta(yv;x)$ (and $U_x$ by $x\leftrightarrow y$) contributes
\begin{equation}\label{eq:pinmixed}
 \prod_{n=0}^{k-1} U_y(zy^n)\,U_x(D_{ji}x^{-1-n})
 =\frac{\mathcal{T}(z)}{\mathcal{T}(D_{ji})},
\end{equation}
by telescoping the theta ratios at $z, y^k z, q^k z$ and shifting the middle argument in each nome. For $j\in J$ the extra factor is $\mathcal{T}(w)/\mathcal{T}(D_{ij})$, and both appear for $j\in I\cap J$. Equations \eqref{eq:pinspect}--\eqref{eq:pinmixed} match the exact ratio of \eqref{eq:HT} between $(I,J)$ and $(I\cup\{i\},J\cup\{i\})$. Combining with the intersection ratio $q^{k(a+b)+k^2}$ and the equality of the rank weights proves \eqref{eq:pinstep}. At generic fugacities different colors fix disjoint sets of eigenvalues, so the corresponding residues commute. Each pair $(I,J)$ thus occurs exactly once in \eqref{eq:jointall}, starting from $(I\setminus J,J\setminus I)$.

\paragraph{Pole chains and off-diagonal terms.}
The first pole in \eqref{eq:bothpins} sets the fundamental bosonic weight $\alpha_i/v$ to $1$, and each subsequent pole sets an adjoint weight $Yv_{\mathrm{old}}/v_{\mathrm{new}}$ to $1$. The $k$-dimensional cyclic subspace has basis $e,Ze,\ldots,Z^{k-1}e$, with $Z$ a nilpotent shift of weight $Y$ and dual framing at the $x$ node. The interaction \eqref{eq:pinfree} with the remaining eigenvalues extends the correction from $(k,k)$ to higher wrapping numbers.

For two different colors $i,j$, the pair $(\{i\},\{j\})$ carries the weight $(t^{k_i+k_j}z_j/z_i)^R$. At generic holonomies an $R$-independent change of contour in the original integrals cannot produce $(z_j/z_i)^R$ from the weights $y^{a'R}x^{b'R}$. We therefore start with the modified endpoints in \eqref{eq:flipint} for these two colors and take joint residues only for the remaining colors, as in \eqref{eq:jointall}.

\subsection{The fundamental string at \texorpdfstring{$k=1$}{k=1}}\label{ss:f1}

At $k=1$, the subtraction \eqref{eq:jointall} can be derived directly in the original variables from a finite-rank Ward identity. For the ordinary rank-$n$ Schur measure, denote unnormalized integrals by brackets $\langle\cdot\rangle$ and set
\begin{align}\label{eq:warddefs}
 C(z)&=\frac{(1-xz)(1-yz)}{(1-z)(1-qz)}=\frac{\phi(qz)}{\phi(z)},
 & p_\ell&=\sum_{i=1}^n z_i^\ell,\notag\\
 \widetilde{R}_i&=\prod_{j\ne i} C(z_i/z_j),
 & \widetilde{S}_i&=\prod_{j\ne i} C(z_j/z_i).
\end{align}
At any positive rank $n$, we have
\begin{equation}\label{eq:easyward}
 \left\langle\sum_{i=1}^n \widetilde{S}_i\right\rangle
 =\langle p_1 p_{-1}\rangle
 =I_{n,1}^{\mathrm{bare}}.
\end{equation}
For the first equality, observe the rational identity
\begin{equation}\label{eq:wardalg}
 \sum_{i=1}^n z_i\big(\widetilde{R}_i-q^{-1}\widetilde{S}_i\big)=(1-q^{-1})p_1 ,
\end{equation}
which holds because diagonal residues cancel in pairs, the residues of $z_i\widetilde{R}_i$ and $-q^{-1}z_j\widetilde{S}_j$ at $z_i=z_j/q$ cancel via $C(1/(qz))=C(z)$, and sending $z_1\to\infty$ fixes the degree-$1$ homogeneous symmetric polynomial.

Multiply \eqref{eq:wardalg} by $p_{-1}$ and integrate. In the $\widetilde R_i$ term set $w_i=qz_i$. The pair factors $\phi(qz_i/z_j)\phi(z_j/z_i)$ become those of the $\widetilde S_i$ density, and the $w_i$ contour returns to the unit circle without crossing a pole. Relabelling $w_i$ as $z_i$, we obtain
\[
 \big\langle z_i p_{-1}\widetilde R_i\big\rangle
 = q^{-1}\big\langle (z_i p_{-1}+q-1)\widetilde S_i\big\rangle .
\]
The terms containing $z_i p_{-1}$ cancel on the left of the integrated identity, proving the first equality in \eqref{eq:easyward}.

For the second equality, take $|z_i|=|q|^{1/2}$ in the $\widetilde S_i$ integral, keeping $|z_j|=1$ for $j\ne i$. Both $z_i/z_j$ and $qz_j/z_i$ now have modulus $|t|$. The $n$ choices of the distinguished eigenvalue restore the factor $1/(n-1)!$ in $I_{n,1}^{\mathrm{bare}}$.

Now consider a $y$ node of rank $a$. Write $f_a^y=F_a^y(0)$. Charge balance in \eqref{eq:giant} gives $\dot F_a^y=\left.\partial_D F_a^y(D)\right|_{D=0}=(1-y)^2 L_a^y/y$, where $L_a^y$ is the unnormalized integral with insertion $p_1p_{-1}$, continued to giant fugacities $(Y,q)$ ($L_0^y=0$). At $D=q$ in the chamber of Section~\ref{s:pin}, rescaling the original eigenvalue as $v_{\mathrm{old}}=\alpha v$ puts the contour at $|v|=1/|\alpha|>1$ and gives the insertion
\begin{equation}\label{eq:B0C}
 B_0(1/v)B_0(qv/y)=y\,\frac{(1-Yv)(1-qv)}{(1-v)(1-xv)}=y\,C_{Y,q}(v),
\end{equation}
where the subscript denotes evaluating \eqref{eq:warddefs}--\eqref{eq:easyward} at $(Y,q)$ (nome $x=Yq$). We take $|\alpha|$ just below $1$ and shrink all $a$ circles together to just inside the unit circle. The pair ratios are unchanged and the only pole crossed is $v=1$, where the Weyl zero forbids two simultaneous residues. Inside the unit circle, phase averaging gives $y^a$, while the residue of $C_{Y,q}$ at $v=1$ equals $-(1-Y)(1-q)/(1-x)$ times the distinguished-eigenvalue density of \eqref{eq:easyward}. Summing over the $a$ slots gives
\begin{equation}\label{eq:easyprimary}
 F_a^y(q)=y^a\big(f_a^y+H \dot F_a^y\big),\qquad
 \Res^{\,y}F_a^y(q)=y^a H \dot F_a^y ,
\end{equation}
where $\Res^{\,y}$ denotes the first row of \eqref{eq:bothpins}. Inverting variables at the $x$ node gives the partner identities for $F_b^x(q)$.

By \eqref{eq:pinstep} the joint subtraction removes the product of the two single-node residues in \eqref{eq:easyprimary}. This cancels the term $y^a x^b H^2\dot F_a^y \dot F_b^x$ in $F_a^y(q)F_b^x(q)$, leaving
\begin{align}
 F_a^y(q)F_b^x(q)&+\mathbf{1}_{a,b\ge1}q^{1-a-b}\mathcal{H}(q)
                  G_{a-1}^y(q)G_{b-1}^x(q)\notag\\
 &=y^a x^b\Big[f_a^y f_b^x+H\big(\dot F_a^y f_b^x+f_a^y \dot F_b^x\big)\Big].
 \label{eq:by-pair}
\end{align}
Since $R=N-1$ and $I_1\PE[Aq]=H$, this matches the fundamental-string expansion of \cite[eqs.~(56)--(57)]{ISZ} (and the bilinear source term of \cite[Theorem~2]{AB}) term by term. The two terms proportional to $H$ correspond to the string ending on either species of giant \cite{ImF1,Bec24a,ISY,BecF1}. For $a\ge1$, by \eqref{eq:pinfree} and \eqref{eq:pinweight} at $k=1$, the single-node residue satisfies
\begin{equation}\label{eq:F1bridge}
 \Res^{\,y}F_a^y(q)=q^{1-a}R_{1,y}G_{a-1}^y(q).
\end{equation}
Comparing \eqref{eq:F1bridge} with \eqref{eq:easyprimary} at ranks $a$ and $1$ and using \eqref{eq:pinseed} gives, for all $a\ge1$,
\begin{equation}\label{eq:F1test}
 G_{a-1}^y(q)=(qy)^{a-1}\frac{L_a^y}{L_1^y},\qquad
 \mathcal{H}(q)=-q(1-q)^2 L_1^y L_1^x .
\end{equation}

\section{Partial and full pole chains}\label{s:packet}

For $k>1$ the two chains may pin more than $k$ eigenvalues in total, provided at least one chain is incomplete. This follows by writing the charge-$k$ insertion as a product of $k$ elementary ratios of the form \eqref{eq:B0C}.

\subsection{Residues at fixed wrapping numbers}\label{ss:corner}

We use a prime to denote the substitution $(x,y,q)\mapsto(Y,q,x)$ at the $y$ node, so $x=Yq$, $\phi'=\phi_{Y,q}$, $A'=(1-Y)(1-q)/(1-x)$, and $I'_1$ is the primed Cartan factor. At $D=q^k$ we rescale $v$ so that $\alpha=1$. The insertion then factorizes as
\begin{align}
 B_0(1/v)B_0(YDv)
 &=y\,\frac{(1-Yv)(1-q^k v)}{(1-v)(1-Yq^k v)}
   =y\prod_{j=0}^{k-1} C'(q^j v), \label{eq:pack}\\
 C'(w)&=\frac{\phi'(xw)}{\phi'(w)}
       =\frac{(1-Yw)(1-qw)}{(1-w)(1-xw)} .\label{eq:Cprime}
\end{align}
Initially only $r_0=1$ lies near the contour. Taking its residue exposes the next pole $r_1=q^{-1}$ when $k>1$, and successive residues generate the chain
\begin{equation}\label{eq:rj}
 r_j=q^{-j}=Y^j x^{-j},\qquad 0\le j<k.
\end{equation}
These points are nome-$x$ translates of \eqref{eq:bothpins}. Although the shift alters individual single-node residues, its ratio cancels between the two nodes at full occupancy.

For $0\le\ell\le k$, define $J^y_{a,\ell}$ (vanishing for $\ell>a$) by placing the remaining $a-\ell$ variables on outer circles when $\ell>0$ and on inner circles when $\ell=0$. For instance, one may take $0<q<1$ and $0<Y<q^{2k+4}$ with outer radius $q^{-k-1/2}$ and inner radius $q^{1/2}$. Writing $I'_n$ for the central integral \eqref{eq:I} in primed variables, set
\begin{align}
 J^y_{a,\ell}
 &=y^a(-A'I'_1)^\ell\,D'_\ell\,L'_{\ell,k}\,
 I'_{a-\ell}\left[
 \prod_{0\le j<\ell}\phi'(xq^j v)\phi'(q^{-j}/v)
 \prod_{\ell\le j<k} C'(q^j v)\right], \label{eq:slots}\\
 D'_\ell&=\prod_{d=1}^{\ell-1}
       \big(\phi'(xq^d)\phi'(xq^{-d})\big)^{\ell-d},\notag\\
 L'_{\ell,k}&=\prod_{0\le i<\ell\le j<k} C'(q^{j-i})
 =\frac{(q;q)_k}{(q;q)_\ell(q;q)_{k-\ell}}
  \frac{(x;q)_\ell(x;q)_{k-\ell}}{(x;q)_k} .\notag
\end{align}
Put $e_0=1$, $e_\ell=(-1)^{\ell-1}$ for $\ell>0$, and define $J^x_{b,h}$ by $x\leftrightarrow y$. We then have $F_a^y(q^k)=\sum_{\ell=0}^k e_\ell J^y_{a,\ell}$, and the completed coefficient \eqref{eq:two-rank} at ranks $(a,b)$ becomes
\begin{equation}\label{eq:corner}
 \mathcal{C}_{ab}=\sum_{\substack{0\le\ell,h\le k\\(\ell,h)\ne(k,k)}}
         e_\ell e_h\, J^y_{a,\ell}J^x_{b,h}.
\end{equation}
At fixed wrapping numbers $(a,b)$, the integers $\ell,h$ count the eigenvalues pinned by the two chains. The exclusion in \eqref{eq:corner} concerns only the term $(\ell,h)=(k,k)$, even in the sector $(a,b)=(k,k)$ (Figure~\ref{fig:corners}).

\begin{figure}[tbp]
\centering
\begin{tikzpicture}[x=1cm,y=1cm,>=Stealth,font=\small]
 \foreach \ypos/\name/\col in {2.36/v_y/jhepblue,1.02/v_x^{-1}/jhepred}{
   \node[anchor=east] at (0.56,\ypos) {$\name$};
   \draw[->,\col,line width=.8pt] (1.24,\ypos)--(2.88,\ypos);
   \draw[densely dashed,\col,line width=.65pt] (3.27,\ypos)--(4.94,\ypos);
   \fill[\col] (1.08,\ypos) circle[radius=2.6pt] (3.10,\ypos) circle[radius=2.6pt];
   \draw[\col,line width=.9pt] (5.02,\ypos-0.09)--(5.20,\ypos+0.09)
                          (5.02,\ypos+0.09)--(5.20,\ypos-0.09);
   \foreach \xpos/\value in {1.08/1,3.10/q^{-1},5.11/q^{-2}}{
    \node at (\xpos,\ypos-0.38) {$\value$};
   }
 }
 \node at (2.79,-0.33) {(a) Successive poles};
 \begin{scope}[shift={(7.36,0)}]
  \node at (2.05,2.99) {$h$};
  \node at (-0.47,1.21) {$\ell$};
  \foreach \j in {0,1,2}{
   \node at (0.90+1.15*\j,2.51) {$\j$};
   \node at (0.02,1.86-0.65*\j) {$\j$};
  }
  \draw[black!65,line width=.5pt] (0.32,2.83)--(0.32,0.16) (-0.25,2.18)--(3.80,2.18);
  \foreach \j/\k/\val in {0/0/+1,1/0/+1,2/0/-1,0/1/+1,1/1/+1,2/1/-1,0/2/-1,1/2/-1}{
   \node at (0.90+1.15*\j,1.86-0.65*\k) {$\val$};
  }
  \node[draw=jhepred,circle,inner sep=1.6pt,line width=.65pt] at (3.20,0.56) {$0$};
  \node at (1.78,-0.33) {(b) Coefficients in \eqref{eq:corner}};
 \end{scope}
\end{tikzpicture}
\caption{Pole chains for $k=2$. (a) A numerator zero cancels the pole at $q^{-2}$ on each chain. (b) The row $\ell$ and column $h$ count eigenvalues pinned at the $y$ and $x$ nodes, respectively. For $(a,b)=(3,2)$ the excluded term $(\ell,h)=(2,2)$ still contains one integration over a $y$-node eigenvalue.}
\label{fig:corners}
\end{figure}

\paragraph{Successive residues along the chain.}
Let $J_\ell^+$ and $J_\ell^-$ denote \eqref{eq:slots} on the outer and inner circles, respectively. The integrand is obtained by taking successive logarithmic residues at $r_0,\ldots,r_{\ell-1}$, cancelling common factors at each step. At $r_j$ the residue of $C'(q^j v)$ gives $-A'$, and the interaction with each remaining eigenvalue combines with the pair density into $\phi'(xv/r_j)\phi'(r_j/v)$. Pairs of pinned eigenvalues give $D'_\ell$, the unused sources evaluated on them give $L'_{\ell,k}$, and the sum over ordered choices cancels the corresponding Weyl factor.

The product over $j<\ell$ in \eqref{eq:slots} has no poles between the two circles. For $j\ge1$ the pole at $qr_j=r_{j-1}$ is cancelled by a zero from the preceding factor, while the pole at $q$ for $j=0$ lies inside the inner circle. The unused sources telescope to
\begin{equation}\label{eq:unused}
 \prod_{\ell\le j<k} C'(q^j v)
 =\frac{(1-Y q^\ell v)(1-q^k v)}{(1-q^\ell v)(1-Y q^k v)} ,
\end{equation}
so that the only pole encountered at step $\ell<k$ is $r_\ell=q^{-\ell}$. At $\ell=k$ the factor $1-q^k v$ cancels the denominator and the chain terminates. For $\ell=0$, averaging \eqref{eq:unused} over the common phase on the inner circles gives $J^y_{a,0}=y^a f_a^y$.

As we shrink the contours of the remaining eigenvalues together, staggering them slightly near $r_\ell$, the Weyl zero allows at most one eigenvalue to take the residue. For $\ell+1<k$ the next source pole is at $q^{-\ell-1}>r_\ell$. The remaining circles can thus shrink to the inner radius. Hence
\begin{equation}\label{eq:Jrec}
 J_\ell^+-J_\ell^-=J_{\ell+1}^-\qquad(0\le\ell<k),\qquad J_k^+=J_k^- .
\end{equation}
Eliminating the inner integrals recursively from $J_0^+=F_a^y(q^k)$ gives $F_a^y(q^k)=\sum_{\ell=0}^k e_\ell J^y_{a,\ell}$.

To compare $J^y_{a,k}$ with the chain of Section~\ref{s:pin}, use $P_y(x\zeta)=P_y(\zeta)$. Moving the pinned eigenvalues from \eqref{eq:bothpins} to \eqref{eq:rj} changes only the rational endpoint factor in \eqref{eq:pinweight}, replacing $(1-y^k)(1-D)/(1-x^k)$ by $(y;q)_k(1-D)/(x;q)_k$. Their ratio,
\begin{equation}\label{eq:imageratio}
 \frac{(y;q)_k(1-x^k)}{(x;q)_k(1-y^k)},
\end{equation}
inverts under $x\leftrightarrow y$ and cancels between the two nodes. Rescaling the remaining variables from circles of radius $q^{-k-1/2}$ to unit circles gives $\alpha=q^{k+1/2}$ and $\beta=Yq^{-1/2}$. Both lie between $xY$ and $1$, so \eqref{eq:pinfree} applies in the enlarged domain of Section~\ref{s:pin}. Since $e_k^2=1$, the two full chains give, for $a,b\ge k$,
\begin{equation}\label{eq:cornermatch}
 J^y_{a,k}J^x_{b,k}
 =\frac{\Res_1\mathcal{J}_{ab,0}}{q^{ab}y^{aR}x^{bR}}
 =-q^{k^2-k(a+b)}\mathcal{H}(q^k)\,G^y_{a-k}G^x_{b-k}.
\end{equation}
Subtracting \eqref{eq:cornermatch} from $F_a^y(q^k)F_b^x(q^k)$ reproduces \eqref{eq:two-rank} and establishes \eqref{eq:corner}.

For $k=1$ the three terms $(0,0),(1,0),(0,1)$ give \eqref{eq:by-pair}. For $k=2$, \eqref{eq:Jrec} gives $F_a^y(q^2)=J^y_{a,0}+J^y_{a,1}-J^y_{a,2}$ and similarly for the $x$ node. The joint residue removes $J^y_{a,2}J^x_{b,2}$ from the product, leaving both $-J^y_{a,1}J^x_{b,2}$ and $-J^y_{a,2}J^x_{b,1}$.

For general $k$, rescaling $v\mapsto v/\sqrt{x}$ in $J^y_{a,k}$ identifies the remaining integrand with that of $a-k$ colors interacting with $k$ unit-flux colors in the primed variables. The latter have fixed relative holonomies and carry no extra Weyl denominator.

\subsection{Contour deformations for concentric tubes}\label{ss:localdisp}

For each disjoint pair $(I,J)$ in \eqref{eq:jointall} we apply the exclusion in \eqref{eq:corner} separately to each $i\notin I\cup J$, retaining all interactions among colors. We sum over $0\le\ell_i,h_i\le k_i$ with $(\ell_i,h_i)\ne(k_i,k_i)$. Terms with $\sum_i\ell_i$ or $\sum_i h_i$ exceeding the respective rank vanish.
\begin{enumerate}
\item At the $y$ node take the first $\ell_i$ residues at $\alpha_i q^{-j}$ ($0\le j<\ell_i$) for each $i\notin I\cup J$, and at the inverted $x$ node take the first $h_i$ residues at $\delta_i^- q^{-j}$ ($0\le j<h_i$), summing over distinct ordered slots.
\item For the remaining eigenvalues use the inner contour of \eqref{eq:slots} along ray $i$ if the occupation number at that node is zero, and the outer contour otherwise. Leave the contour unchanged for $i\in I\cup J$. Multiply by $\prod_{i\notin I\cup J} e_{\ell_i}e_{h_i}$.
\end{enumerate}

To justify this prescription, take $0<q<1$ and $Y$ as in Section~\ref{ss:corner} with $k=\max_i k_i$. Choose the $\alpha_i$ with distinct phases, $|\alpha_i|=1$ for $i\notin I\cup J$, and $q^{1/2}<|\alpha_i|<1$ otherwise. The poles of each color and their $q$-translates lie on the same ray. Take a common smooth star-shaped contour for the remaining eigenvalues, with the prescribed radii and radius $1$ for $i\in I\cup J$. A pair pole requires a positive real ratio different from $1$, whereas the contour meets each ray only once. Thus radial deformations cross no pair poles. By compactness this holds in a small complex neighborhood, so \eqref{eq:Jrec} applies independently on each ray with $i\notin I\cup J$.

We now compare \eqref{eq:rj} with \eqref{eq:bothpins}. For a spectator $j\ne i$ set $z=\delta_j^+/\delta_i^+$ and $w=\delta_j^-/\delta_i^-$. The unmodified endpoint factors involving $z$ on the two chains telescope to
\begin{equation}\label{eq:spectshift}
 \prod_{n=0}^{k_i-1}\frac{1-y z q^n}{1-z q^n}\,
               \frac{1-z q^{k_i-n}}{1-y z q^{k_i-1-n}}
       =\frac{1-D_{ji}}{1-z},
\end{equation}
and those involving $w$ give $(1-D_{ij})/(1-w)$. For a modified endpoint ($j\in I$ or $j\in J$), $U_y(xv)=q U_y(v)$ and $U_x(yv)=q U_x(v)$ introduce cancelling powers $q^n$ and $q^{-n}$ in \eqref{eq:pinmixed}.

Once both chains for color $i$ are full, each remaining $y$-node eigenvalue carries $B_1(\alpha_i/v)B_1(\beta_i v)$. By \eqref{eq:endflip} the inner poles are at $q\alpha_i x^n$ and $Yx^{n+1}/\beta_i$, the outer poles at $\alpha_i/(Yx^{n+1})$ and $1/(q\beta_i x^n)$, with $n\ge0$. For $|\alpha_i|=1$ and $|\beta_i|=Yq^{k_i}$ we have
\[
 |v|\le\max(q,Yq^{1-k_i})<1
 \quad\text{or}\quad
 |v|\ge\min\big((xY)^{-1},(q|\beta_i|)^{-1}\big)>q^{-k-1/2}.
\]
We can therefore return the contour to radius $1$ on this ray, and likewise at the inverted $x$ node in its own domain. Each pair of full chains gives \eqref{eq:pinstep} in the presence of the other colors, and expanding $\prod_{i\notin I\cup J}(1-\Res_i)$ gives the stated prescription. Each term admits meromorphic continuation separately at the two nodes (Appendix~\ref{ap:occupancy}).

\section{Discussion}\label{s:conclusions}

For a single tube a joint choice of contours resolves the discrepancy at $2k$ giants discussed in \cite[Sec.~6]{ISZ}. With the same classical and intersection weights, the rank-two matrix \eqref{eq:two-rank} rules out independent contours depending only on the respective node ranks. Cancelling the pole at $u=1$ in \eqref{eq:threshold} leaves the regular part undetermined. The full correction $D^R\mathcal H(D)$ at this level comes from the pole at $z=D^{-1}$, which coincides with the $(k,k)$ vacuum pole at $D=q^k$.

At $k=1$ the Ward identity \eqref{eq:easyward} shows how the joint residue prevents double counting of the fundamental string. For $k>1$ both chains may be occupied, even with $\ell+h>k$, provided at least one is incomplete. The interaction \eqref{eq:pinfree} between the pinned and remaining eigenvalues extends the correction to higher wrapping numbers. It would be interesting to see whether localization on the intersecting giants yields this exclusion rule through a Jeffrey--Kirwan prescription for the two nodes.\footnote{For bulk derivations of giant graviton expansions without line defects see \cite{EMR1,EMR2,DLPS,LS,BG}. A different form of the half-BPS expansion is reproduced by pairs of D5-branes extending in the radial direction of $\mathrm{AdS}_5$ \cite{DMN}.}

For concentric tubes the first correction occurs at $m=2\min_i k_i$. After Weyl projection the leading difference \eqref{eq:projectedwall} from the source-free level at the same neutral rank $R$ is independent of the multiplicity of the smallest charge. At fixed holonomies, however, terms in which the two ends lie on different tubes carry factors $(z_j/z_i)^R$ which an $R$-independent change of contour in the original integrals cannot generate. A worldvolume derivation of the modified endpoint factors in \eqref{eq:flipint} would clarify the origin of these terms.

A related question is why the tube describes the unscreened sector at large $N$. For $k\ge2$ its index differs from the normalized correlator of the symmetric Wilson line and its conjugate, and the same holds for any symmetric polynomial in the holonomy \cite[Sec.~2]{ISZ}. S-duality relates the symmetric Wilson line to the full magnetic line, including the monopole-bubbling contributions \cite{GOP,IOT,GKL,BDM,Br}.\footnote{For a related problem with a Nahm pole boundary see \cite{Li}.} At finite $N$ the holonomy integrals can select $R$-dependent Fourier modes. How the magnetic wrapping sectors reorganize under S-duality in the presence of screening remains open.

\begin{samepage}
\acknowledgments
This work was motivated by the talks of Min-xin Huang and Yosuke Imamura at the workshop ``Exact Methods in Strings and QFTs'' (EMSQ2026) at the Shanghai Institute for Mathematics and Interdisciplinary Sciences (SIMIS). Generative AI tools assist the writing, literature searches, coding and analytic checks. K.Z. (Hong Zhang) is supported by a classified fund from Shanghai Municipality.\par
\end{samepage}

\appendix

\section{Transfer matrices and single-tube residues}\label{ap:transfer}

\subsection{Derivation of the boundary factor}\label{ap:boundary}

Let $\Lambda$ be diagonal with entries $Y_j=\xi\eta q^j$ for $j<0$ and $1$ for $j\ge0$, and restrict to the finite section $[-M,L)$ \emph{after} performing the full-lattice conjugation \eqref{eq:band},
\begin{equation}\label{eq:CDB}
 \Lambda^{-1}\mathcal{L}_1=C\,\widetilde{\mathcal{L}}_0\,B,\qquad
 C=\Lambda^{-1}\psi(S)\Lambda,\qquad
 \widetilde{\mathcal{L}}_0=\Lambda^{-1}\mathcal{L}_0,\qquad
 B=\psi(S)^{-1}P(S).
\end{equation}
At either end of the lattice, $\widetilde{\mathcal{L}}_0$ approaches $1$ with exponentially small errors at each fixed $\epsilon$ degree, controlled by $x^j, q^j$ on the right and $y^{-j}, q^{-j}$ on the left. The operator $C$ tends to the Toeplitz symbol $\psi(w/q)$ on the left and $\psi(w)$ on the right, and in any finite section $C$ is strictly similar to the section of $\psi(S)$.

To isolate the boundary terms we work modulo $\epsilon^{s+1}$ at fixed $s\ge0$. Products and inverses of deformations of the identity then have finite bandwidth even on finite sections, and the degree-zero diagonal of $\widetilde{\mathcal L}_0$ has bounded inverse at generic fugacities. The section of a product differs from the product of the sections only by paths crossing a cut. Multiplying by the section inverses extends this support by a bounded number of sites.

It follows that only two strips of bounded width contribute to the ratio of the section determinant of $C\widetilde{\mathcal L}_0 B$ to the product of the three section determinants. As $M,L\to\infty$ the strips separate and $\widetilde{\mathcal L}_0$ may be replaced by $1$ in each of them, reducing the calculation of $\mathcal B$ to two half-line determinants.

For a left half-line cut retaining sites $0,1,\ldots$, let $T$ denote Toeplitz compression. Given symbols with $\log a=f_++f_-$ and $\log b=g_++g_-$ split into strictly positive and strictly negative powers of $w$, the cut defect is
\begin{equation}\label{eq:cutdefect}
 \det\big(T(ab)\,T(b)^{-1}T(a)^{-1}\big)
        =\exp\sum_{m\ge1} m\, f_m g_{-m},
\end{equation}
where $f_m$ and $g_m$ are the Fourier coefficients of the two logarithms. Triangularity implies $T(a)=\exp T(f_-)\exp T(f_+)$, so after cancellation and conjugation the operator on the left of \eqref{eq:cutdefect} is the multiplicative commutator $\exp(M_-)\exp(M_+)\exp(-M_-)\exp(-M_+)$ with $M_-=T(g_-)$ and $M_+=T(f_+)$. Rescaling $M_-\mapsto s M_-$ and differentiating the log-determinant gives $\tr(M_- - \e^{M_+}M_-\e^{-M_+})=\tr[M_-,M_+]$, because the first commutator is supported near the cut at each $\epsilon$ degree and all higher nested commutators have zero trace. Integrating in $s$ and using $\tr[T(w^{-m}),T(w^n)]=m\,\mathbf{1}_{m=n}$ ($m,n\ge1$) establishes \eqref{eq:cutdefect}. Reversing Fourier indices gives the right-cut rule. Applying both cuts to the negative and positive triangular factors of a single symbol $a$ yields the finite-section limit $\exp\sum_{m>0} m f_m f_{-m}$.

Writing $a_m=[w^m]\log\psi$, $p_m=[w^m]\log P$, and $b_m=p_m-a_m$ temporarily, the two section limits and two half-line defects combine into
\begin{align*}
 \log\mathcal{B}
 &=\sum_{m>0} m\big(a_m a_{-m}+b_m b_{-m}+q^{-m}a_m b_{-m}+a_{-m}b_m\big)\\*
 &=\sum_{m>0} m\big(p_m p_{-m}+(q^{-m}-1)a_m b_{-m}\big)\\*
 &=\sum_{m>0}\frac{1-y^m A_m}{m}\sum_{i,j}(\alpha_i\beta_j)^m ,
\end{align*}
using $a_m=q^m(1-y^m)\sum_i\alpha_i^m/(m(1-q^m))$ and $b_{-m}=-y^m(1-x^m)\sum_j\beta_j^m/(m(1-q^m))$. Exponentiating proves \eqref{eq:boundary} coefficientwise at generic fugacities and hence by Laurent continuation.

\subsection{Normalization by spectral projectors}\label{ap:raw}

Let $\Pi_U$ and $\Pi_V$ be the spectral projectors onto the simple eigenvalue $1$ of $U$ and $V$ in the companion representation \eqref{eq:Tmap}. Marking word or path sums evaluated with the companion-space boundary vectors
\begin{equation}\label{eq:rawvec}
 p^\circ=E^*\Pi_U,\qquad v^\circ=\Pi_V E
\end{equation}
by a superscript $\circ$ absorbs both boundary overlaps of \eqref{eq:section} without switching to the eigenbasis. By \eqref{eq:grand}, \eqref{eq:boundary} at $\epsilon=1$, and \eqref{eq:stable},
\begin{equation}\label{eq:raw}
 W_R^\circ=\frac{\mathcal{B}}{\poch{q}{q}}\, I_R[h],
 \qquad
 W_\infty^\circ=
 \frac{1}{\poch{x}{x}\poch{y}{y}\prod_{i,j}(1-\delta_i^+\delta_j^-/y)} .
\end{equation}
Throughout $0<|x|,|y|<1$ with $|z_i|=1$, one has $|\delta_i^+\delta_j^-/y|\le |x|<1$, so $W_0^\circ$ and $W_\infty^\circ$ are both nonvanishing and the vacuum eigenvalues of $U,V$ stay simple even when other eigenvalues coalesce. Because the normalized annular expressions \eqref{eq:annulus} are independent of boundary normalization, they agree identically whether evaluated with $(v,p)$ or $(v^\circ,p^\circ)$. We can thus let holonomies coincide without a singular change of basis.

\subsection{The highest power of the flavor fugacity}\label{ap:sharpness}

Take $g\ge1$ and $R+2g-1\ge0$. To attain the minimal radial degree $g^2$ in \eqref{eq:cost} (before multiplying by $t^{gR}$), a lattice path must be sorted outside the square from $(b,a)=(0,g)$ to $(g,0)$. Inside that square it must be a Dyck path of height $\mathsf{h}=g-a-b\ge0$, with vertical steps raising $\mathsf{h}$ and horizontal steps lowering it. Any horizontal step at $\mathsf{h}\le0$ followed later by a vertical step admits a strictly cheaper adjacent swap just before the next vertical step, while every inversion on a Dyck path sorts at zero excess cost. Moreover, \eqref{eq:cost} restricts every visited state inside the square to $c_T\le \mathsf{h}$. On the left tail the final vacuum component is $1$ to leading order, and the right end projects onto the vacuum.

Label vertices along the Dyck path by $n=b-a=-g,\ldots,g$. When $\mathsf h>c_T$, the $\ell=-1$ term in \eqref{eq:polar} cancels the phase of $\lambda_T$ and contributes $-Z^{-1}u^{-n}$. A vertical step also gives the transition matrix $W_*=W|_{t=0}$. When $\mathsf h=c_T$, the step gives $u^{s_T}w_T$ and the resolvent gives $(Zu^{n+s_T}w_T)^\ell$ for $\ell\ge0$. This includes the terminal vacuum vertex at $n=g$. Since $\sum_{n=-g}^g n=0$, the total exponent of $u$ and the condition for extracting $Z^R$ are, respectively,
\begin{equation}\label{eq:tiesum}
 \sum_{\mathsf h=c_T}(n+s_T)(\ell+1),\qquad
 \sum_{\mathsf h=c_T}(\ell+1)=R+2g+1 .
\end{equation}
At the initial vertex $n=-g$ we always have $\mathsf h=c_0=0$. Every vertex satisfies $s_T\le a$ (so the state can return to the vacuum) and $b\le g-a$, whence $n+s_T=b-a+s_T\le g$, with equality only at $n=g$ in the vacuum. For $R+2g-1\ge0$, the unique maximal $u$-exponent is $g(R+2g-1)$, achieved solely when $\mathsf h>c_T$ at every interior vertex, with $\ell=0$ at $n=-g$ and $\ell=R+2g-1$ at $n=g$. The Dyck path must therefore be primitive, and its $2g-1$ interior signs multiply to $-1$.

For $r>0$, a state containing a small root outside $S_*$ cannot return to the vacuum under $W_*$, since the corresponding column weight in \eqref{eq:b-limit} vanishes. Modulo such states, $W_*e_0=e_0+\varpi$, where $\varpi$ is a linear combination of one-slot replacements with both colors in $S_*$, all of cost $c_*=2k_*-1$. By \eqref{eq:nil}, $W_*\varpi=-(e_0+\varpi)$. The height projections preserve the span of $e_0,\varpi$. At heights $\mathsf h\le c_*$ the strict bound $c_T<\mathsf h$ retains only $e_0$, and above $c_*$ both vectors survive.

An excursion above $c_*$ with two or more upward steps has zero weight by $W_*^2=0$, since the intervening horizontal steps leave the amplitude unchanged. A single step up to $c_*+1=h_*$ followed by a step down projects back onto $e_0$ with coefficient $+1$. Thus precisely the primitive paths of height at most $h_*=2k_*$ survive, each with weight $+1$ before the overall minus sign. For $r=0$ only the vacuum exists and the height restriction drops out.

Because at least one primitive Dyck path of height at most $2$ exists at every semilength $g\ge1$, this extremal count is strictly positive and independent of the color fugacities $z_i$. Since $I_{\mathrm{st}}[h]$ has constant term $1$ and the zeroth-order outer Weyl integral \eqref{eq:E} sends $1$ to $1$, generic-$u$ sharpness holds both before and after restoring prefactors and applying $\mathcal{E}_{\mathbf k}$.

\subsection{Single-tube radial bounds and base residues}\label{ap:singlebase}

Write $c=h_*-1$. Consider an outgoing residue starting in state $\sigma'\in\{0,1\}$ with $\bar a=a+\sigma'$ vertical steps left and initial excess $\bar c=c\sigma'$. After $i$ vertical and $j$ horizontal steps, the power of $t$ multiplying $Z$ in the resolvent \eqref{eq:polar} is $j-i+c\rho-\bar c$ in eigenstate $\rho\in\{0,1\}$. Including the departure factor, its radial cost is at least $(\bar c+i-j)_+ + 2j\,\mathbf{1}_{\mathrm{vertical}}$. This also holds at the initial site with its resolvent omitted because the initial eigenvalue costs $\bar c$. The sorting argument of Section~\ref{s:annuli} bounds the total radial degree below by
\begin{equation}\label{eq:polesort}
 \sum_{i=0}^{\bar a-1}(\bar c+i)+\sum_{j=0}^{\bar a+\bar c-1}(\bar a+\bar c-j)
 =\binom{\bar c+1}{2}+2\bar c\bar a+(\bar a)^2 .
\end{equation}
At $a=0$ this equals $0$ for $\sigma'=0$ and $\binom{c+1}{2}+2c+1$ for $\sigma'=1$. As seen from \eqref{eq:r11} below, $r_{0,0}$ and $r_{1,1}$ attain these exact orders. Dividing by $r_{0,0}$ and $r_{1,1}$ in \eqref{eq:fg} therefore proves \eqref{eq:singlebudget}.

The four single-tube base residues entering \eqref{eq:factor} are
\begin{align}
 r_{0,0}&=\frac{1}{\poch{x}{x}},&
 r_{1,1}&=\frac{d(1-y)(1-D)}{1-d}
            \frac{\poch{x}{x}}{\poch{Dx}{x}\poch{1/D}{x}},\label{eq:r11}\\
 l_{0,0}&=\frac{1-dy^2}{(1-d)\poch{y}{y}},&
 l_{0,1}&=\frac{\poch{y^2}{y}}{d\,\poch{dy^3}{y}\poch{1/d}{y}} .
 \label{eq:l01}
\end{align}
Here $r_{0,0}=1/\poch{x}{x}$ is immediate from \eqref{eq:R}. For $r_{1,1}$, summing over the $j\ge0$ horizontal steps before the unique vertical step gives, apart from $V_{01}=d(1-y)(1-D)/(1-d)$ from \eqref{eq:Wsingle},
\begin{equation}\label{eq:r11sum}
 \sum_{j\ge0}\frac{(qd)^j}{(x;x)_j\poch{x^j/D}{x}}
 =\frac{1}{\poch{1/D}{x}}\sum_{j\ge0}\frac{(1/D;x)_j}{(x;x)_j}(Dx)^j
 =\frac{\poch{x}{x}}{\poch{Dx}{x}\poch{1/D}{x}},
\end{equation}
by the $q$-binomial theorem, proving \eqref{eq:r11}.

For $L_0(z)=(f_0(z),g_0(z))^{\mathrm{t}}$, \eqref{eq:L} gives $g_0(z)=zf_0(z)+yf_0(yz)$ and a second-order $y$-difference equation for $f_0(z)$. Writing $f_0(z)=\Phi(z)/\poch{z}{y}$ turns it into
\begin{equation}\label{eq:Phirec}
 (1-dz)\Phi(z)=\big(1+dy^2-dy(1+y)z\big)\Phi(yz)-dy^2(1-yz)\Phi(y^2z),
 \qquad \Phi(0)=1 ,
\end{equation}
solved by
\begin{equation}\label{eq:Phisol}
 \Phi(z)=\sum_{n\ge0}\frac{(y^2;y)_n}{(dy^3;y)_n}(dz)^n,\qquad
 \Phi(1)=\frac{1-dy^2}{1-d},
\end{equation}
where $\Phi(1)$ follows from the basic Gauss sum with base $y$ and parameters $(y^2,y,dy^3)$ (or by telescoping consecutive differences). Since the coefficients of $(dz)^n$ converge exponentially to $\poch{y^2}{y}/\poch{dy^3}{y}$,
\begin{equation}\label{eq:Philim}
 \lim_{z\to 1/d}(1-dz)\Phi(z)=\frac{\poch{y^2}{y}}{\poch{dy^3}{y}} .
\end{equation}
Projecting $L_0(z)$ onto $p_0$ at $z=1$ and onto $p_1$ at $z=1/d$ yields \eqref{eq:l01}. Combining all four factors in $\mathcal{H}(D)=l_{0,1}r_{1,1}/(l_{0,0}r_{0,0})$ produces \eqref{eq:theta}.

\section{Giant graviton integrals from bordered determinants}\label{ap:open}

\subsection{Dual representation of outgoing residues}\label{ss:reverse}

Work in the root eigenbasis of Section~\ref{s:transfer}, with vacuum wedge $|0\rangle$ and dual row $\langle 0|$. Order each index set increasingly, orienting $|T\rangle$ by replacing the selected large roots in their slots with the selected small roots in order (equivalently, creating the small roots from the left in increasing order and contracting the large roots in reverse written order).

For $r=1$ and $d=\alpha\beta$, the relation to the eigenvectors of Section~\ref{s:single} is
\[
 \diag(\beta,1)\,v_{\beta^{-1}}=\frac{v_0}{\beta^{-1}-\alpha},
 \qquad
 \diag(\beta,1)\,v_\alpha=-\frac{v_1}{\beta^{-1}-\alpha}.
\]
The two conventions differ by a sign in both $r_{1,1}/r_{0,0}$ and $l_{0,1}/l_{0,0}$, with no effect on $F,G$ or $\mathcal H$.

Define the elliptic Fourier kernel (with $p=x$ in this subsection and the next)
\begin{equation}\label{eq:Kxi}
 K_\xi(z;p)=\sum_{n\in\bZ}\frac{z^n}{1+\xi p^n}
    =\frac{\poch{p}{p}^2\theta(-\xi z;p)}
                  {\theta(-\xi;p)\theta(z;p)} ,
 \qquad |p|<|z|<1 ,
\end{equation}
where $\xi$ is an auxiliary parameter.

Let $A$ be the number of remaining vertical steps. For integers $n_1<\cdots<n_A$ define
\begin{align}
 \chi_T(\mathbf n)&=
 \langle 0|W U^{n_2-n_1}W\cdots U^{n_A-n_{A-1}}W|T\rangle
       \lambda_T^{-n_A},\label{eq:chiT}\\
 \Psi_{A,T}(\xi)&=\sum_{n_1<\cdots<n_A}
       \chi_T(\mathbf n)\prod_{i=1}^A\frac{Y^{n_i}}{1+\xi x^{n_i}} ,
 \label{eq:Psi}
\end{align}
with the empty expression equal to $\mathbf{1}_{T=0}$. In the chamber \eqref{eq:flipch}, \eqref{eq:Psi} converges normally away from its $\xi$-poles. At fixed $A$, the powers of $U$ are bounded. For $n_A>0$, the weight of the largest momentum decays as $|Y/\lambda_T|^{n_A}$, while each negative momentum $n_i$ contributes a factor of order $|x/Y|^{|n_i|}$. We claim that
\begin{equation}\label{eq:reverse}
 \Psi_{A,T}(\xi)=
 \frac{\theta(-\xi Y^A/\lambda_T;x)}{\theta(-\xi;x)}\,
 Y^{\binom A2}\lambda_T^{-A}\frac{r_{A,T}}{r_{0,0}} .
\end{equation}

To see this, restrict the sum to $[-M,L)$ and multiply by the finite ratio $\prod_{n=-M}^{L-1}(1+\xi x^n)\big/\prod_{n=-M}^{-1}(\xi x^n)$. Inserting $Y^n V$ at chosen momenta and $U$ or $\xi x^n U$ elsewhere, multiplying in increasing momentum order from left to right, and taking the matrix element from $|T\rangle$ to $\langle 0|$ divided by $\lambda_T^L$ reproduces the weighted sum (using $\langle 0|U=\langle 0|$, $U|T\rangle=\lambda_T|T\rangle$, and $V=WU$ at the rightmost chosen letter). As $M,L\to\infty$, the scalar prefactor converges to $\theta(-\xi;x)$.

Extracting $[\xi^0]$ in decreasing momentum order leaves $M$ horizontal letters $\xi x^n U$, $A$ vertical letters $Y^n V$, and $L-A$ plain $U$'s. The sorted reference word places plain letters first, then verticals, then horizontals, with site weight $Y^{\binom A2}$. Deleting plain letters, each horizontal before a vertical costs $x/Y=q$. A plain letter after $i$ verticals and $j$ horizontals in state $S$ carries weight $Y^i x^j\lambda_S/\lambda_T$ after absorbing $L-A$ powers of $\lambda_T$. The initial site has weight $1$ and absorbs all unused plain letters, while every subsequent site sums geometrically as $L\to\infty$ in \eqref{eq:flipch}. The product of these absolute geometric sums is bounded uniformly in the horizontal length by
\[
 \prod_{\substack{0\le i\le A,\ j\ge0\\i+j>0}}
 (1-|Y|^i |x|^j/|\lambda_T|)^{-1}<\infty
\]
in \eqref{eq:flipch}. Only the $A$ vertical steps can change the state, so at fixed $A$ the number of state choices and the transition factors are bounded as well. The sum of $|q|^{\#\text{inversions}}$ over the remaining paths is at most $\prod_{i=1}^A(1-|q|^i)^{-1}$. Taking $M,L\to\infty$ now gives $Y^{\binom A2}\lambda_T^{-A}r_{A,T}$ with the initial resolvent omitted.

Finally, $\theta(-\xi;x)\Psi_{A,T}(\xi)$ is holomorphic on $\bC^\times$ by cancellation of simple poles, and shifting all momenta by $1$ multiplies it by $\lambda_T/(\xi Y^A)$ under $\xi\mapsto x\xi$. Its constant term fixes it uniquely via the Laurent recurrence. Since $[\xi^0]\theta(-\xi Y^A/\lambda_T;x)=1/\poch{x}{x}=r_{0,0}$ by \eqref{eq:r11}, this proves \eqref{eq:reverse}.

\subsection{Wick contractions and the elliptic Cauchy determinant}\label{ap:openwick}

Put $S(v)=Q(1/v)/P(1/v)=\mathcal{S}_0(v)$. For $I=\{i_1,\ldots,i_s\}$ and $J=\{j_1,\ldots,j_s\}$, define
\begin{equation}\label{eq:openblocks}
 M_{kl}^{\mathrm{mom}}=\CT_v\, S(v)v^{n_k-n_l},\qquad
 P^{\mathrm{end}}_{kh}=\beta_{j_h}^{-n_k},\qquad
 M^{\mathrm{end}}_{hl}=\alpha_{i_h}^{-n_l}.
\end{equation}
The matrix element \eqref{eq:chiT} equals the bordered determinant
\begin{equation}\label{eq:openwick}
 \chi_T(\mathbf n)=
 \left(\prod_{i\in I} b_{\alpha_i}\right)
 \det\begin{pmatrix}
 M^{\mathrm{mom}}&P^{\mathrm{end}}\\ M^{\mathrm{end}}&0
 \end{pmatrix},
\end{equation}
where $b_{\alpha_i}$ is the column weight in \eqref{eq:W}. To see this, let $c^\dagger$ and $c$ denote exterior creation and contraction. Commuting the powers of $U$ through $W$ gives $U^nWU^{-n}=y^r-c^\dagger(\rho^n)c(b\rho^{-n})$, with the powers taken componentwise. Contraction in the vacuum with all large roots filled gives
\[
 y^r\mathbf{1}_{k=l}+
 \begin{cases}
 -\sum_{\rho\ \mathrm{large}} b_\rho \rho^{n_k-n_l}, & k\le l,\\
 \phantom{-}\sum_{\rho\ \mathrm{small}} b_\rho \rho^{n_k-n_l}, & k>l ,
 \end{cases}
\]
which equals $M^{\mathrm{mom}}_{kl}$ by partial fractions of $S(v)=y^r+\sum_\rho b_\rho\rho/(v-\rho)$. The extra creations for $I$ and contractions for $J$ supply the lower-left and upper-right blocks (with $2s$ cancelling minus signs) and zero mutual contractions. Expanding in the diagonal scalar $y^r$ proves \eqref{eq:openwick}.

Set $A=a+s$ and form the two $A$-tuples
\[
 v=(v_1,\ldots,v_a,\beta_{j_1}^{-1},\ldots,\beta_{j_s}^{-1}),
 \qquad w=(v_1,\ldots,v_a,\alpha_{i_1},\ldots,\alpha_{i_s}) .
\]
Expanding \eqref{eq:openwick} along its last $s$ rows and columns and applying Andr\'eief's identity to the remaining $a$ moments gives
\begin{equation}\label{eq:openkernel}
 \Psi_{a+s,T}(\xi)=
 \frac{(-1)^s\prod_{i\in I}b_{\alpha_i}}{a!}
 \CT_{v_1,\ldots,v_a}
 \prod_{l=1}^a S(v_l)\,
 \det_{1\le k,l\le A} K_\xi(Yv_k/w_l;x),
\end{equation}
where $(-1)^s$ comes from swapping the two column blocks (already visible at $a=0$) and every kernel argument satisfies $|x|<|Yv_k/w_l|<1$ in \eqref{eq:flipch}.

For two $n$-tuples $\mathbf z$ and $\mathbf z^\prime$ define the elliptic Cauchy determinant
\begin{align}
 \mathcal{K}_p(\mathbf z,\mathbf z^\prime)
 &=\frac{\theta(-\xi;p)}
        {\theta(-\xi\prod_l z_l z'_l;p)}
       \det_{1\le l,h\le n} K_\xi(z_l z'_h;p) \notag\\
 &=\poch{p}{p}^{2n}
 \frac{\prod_{l<h} z_h z'_h\,
       \theta(z_l/z_h;p)\theta(z'_l/z'_h;p)}
      {\prod_{l,h}\theta(z_l z'_h;p)} ,
 \label{eq:ellcauchy}
\end{align}
which is independent of $\xi$. Set $\mathcal{K}_x^T=\mathcal{K}_x(Y/\beta_J,1/\alpha_I)$. Separating the $s$ fixed arguments in the $A\times A$ determinant in \eqref{eq:openkernel} gives, for each integration variable $v$, the cross factor
\[
 D_T^{-1}\prod_{i\in I}
       \frac{\theta(\alpha_i/v;x)}{\theta(Yv/\alpha_i;x)}
 \prod_{j\in J}
       \frac{\theta(\beta_j v;x)}{\theta(Y/(\beta_j v);x)} .
\]
Pulling out $D_T^{-a}$ turns $S(v)$ into $\mathcal{S}_T(v)$ of \eqref{eq:flipint}, while the $a\times a$ block gives the Schur measure (with full Cartan factors) times $Y^{\binom a2}$ by \eqref{eq:grand}. Comparing with \eqref{eq:reverse} at $A=s$ and $A=a+s$ yields
\begin{equation}\label{eq:openright}
 \frac{r_{s,T}}{r_{0,0}}=
 (-1)^s\lambda_T^s Y^{-\binom s2}
              \mathcal{K}_x^T\prod_{i\in I} b_{\alpha_i},
 \qquad
 \frac{r_{a+s,T}}{r_{s,T}}=\mathcal{F}_{a,T}^y .
\end{equation}
Moving out of \eqref{eq:flipch} while keeping $|x|,|xy|<1$ and $|\lambda_T|<1$ for all nonempty $T$, the horizontal sums in \eqref{eq:R} converge uniformly on compact subsets away from divisors, continuing \eqref{eq:openright} meromorphically to the physical small-$t$ domain with independent sources.

\subsection{The incoming residues}\label{ap:scat}

To compute $l_{0,T}$, work initially in the incoming chamber $|y|<\min_T|\lambda_T|$ with $|\alpha_i|,|\beta_j|<1$ and generic distinct colors, choosing $\eta\ne0$ off the countable exceptional set. Consider the difference equation
\begin{equation}\label{eq:scat}
 \big[P(S)+\eta y^n Q(S)\big]w_n=0,\qquad S w_n=w_{n-1}.
\end{equation}
Writing $P(S)=A(S)B(1/S)$ with $A(v)=\prod_i(1-\alpha_i v)$ and $B(v)=\prod_j(1-\beta_j v)$, left multiplication by $A(yS)$ gives $B(1/S)(1+\eta y^n)A(yS)A(S)$. The $r$ sequences
\begin{equation}\label{eq:scatsol}
 w_n^{(j)}
 =\beta_j^{-n}\sum_{m\ge0}
         \frac{h_m(\alpha,y\alpha)\,\beta_j^m}{1+\eta y^{n-m}},
 \qquad
 \frac{1}{A(v)A(yv)}=\sum_{m\ge0}h_m(\alpha,y\alpha)v^m ,
\end{equation}
satisfy $A(yS)A(S)w_n^{(j)}=\beta_j^{-n}/(1+\eta y^n)$, so the residual of \eqref{eq:scat} is killed by $A(yS)$ and decays as $n\to-\infty$. Since $|y\alpha_i|<1$, it vanishes identically. As $n\to-\infty$, $w_n^{(j)}$ behaves as $(y\beta_j)^{-n}/(\eta A(y\beta_j)A(y^2\beta_j))$, selecting the $j$-th large mode.

For $|\eta y^n|<1$, we read off the large-$n$ connection coefficients via the exact identity
\begin{equation}\label{eq:splitbil}
 \sum_{m\ge0}\frac{d^m}{1+\eta y^{n-m}}
   =d^n K_\eta(1/d;y)
       +\sum_{h\ge0}\frac{(-\eta y^n)^h}{1-dy^{-h}} ,
\end{equation}
obtained by extending to $m\in\bZ$ and subtracting the $m<0$ tail (first for $1<|d|<1/|y|$, then meromorphically). Set
\begin{equation}\label{eq:cjCi}
 c_j=\frac{1}{A(\beta_j)A(y\beta_j)},\qquad
 C_i=\frac{1}{\prod_{l\ne i}(1-\alpha_l/\alpha_i)
                  \prod_l(1-y\alpha_l/\alpha_i)} .
\end{equation}

Define the half-infinite product
\begin{equation}\label{eq:ELdef}
 E_L=\lim_{M\to\infty}
 \frac{(U+\eta y^{L-1}V)\cdots (U+\eta y^{-M}V)v}
      {\prod_{j=-M}^{-1}\eta y^j}.
\end{equation}
Put $\mathbf w_n^{(j)}=(w_{n+r-1}^{(j)},\ldots,w_{n-r}^{(j)})^{\mathrm t}$ and $d_n=\eta y^n$. The columns propagate by $C(P+d_n Q)$ and \eqref{eq:Tmap} gives
\[
 U+d_n V=\Big(\prod_j\beta_j\Big)(1+d_n y^r)
             \bigwedge\nolimits^r C(P+d_n Q).
\]
At $n=-M$ the wedge of the columns is proportional to $v+O(|y|^M)$ by \eqref{eq:scatsol}. For $n<0$ the normalized step in \eqref{eq:ELdef} is $V+d_n^{-1}U$. In the eigenbasis of $V$ we have $\|V\|=1$, so the negative tail is bounded by $\prod_{n<0}(1+|d_n|^{-1}\|U\|)<\infty$. Since $Vv=v$, extending the product by one site changes its value on $v$ by $O(|y|^{M+1})$ at fixed $L$. Thus the limit exists, the initial error vanishes and the wedge at $L$ is proportional to $E_L$ for generic parameters.

Writing $L_0(z)=\sum_{m\ge0} e_m z^m$ in \eqref{eq:L} and sorting \eqref{eq:ELdef} by the number of $V$ letters gives
\begin{equation}\label{eq:ELsum}
 E_L=\sum_{j\le L}\eta^j y^{\binom j2} e_{L-j},
\end{equation}
since a word with $M+j$ factors $V$ and $L-j$ factors $U$ carries weight $y$ per inversion of its sorted order and the Gaussian factor controls both tails.
Since the only poles of $L_0(z)$ inside $|z|<1/|y|$ come from $(1-zU)^{-1}$, choosing $|y|<\rho<\min_T|\lambda_T|$ yields, as $L,m\to+\infty$ (using the Jacobi triple product in \eqref{eq:ELsum}),
\begin{align}
 e_m&=\sum_T l_{0,T}\lambda_T^m |T\rangle +O(\rho^m),\notag\\
 E_L&=\poch{y}{y}\sum_T l_{0,T}\lambda_T^L
                      \theta(-\eta/\lambda_T;y)|T\rangle +O(\rho^L).\label{eq:ELasymp}
\end{align}

A mode $d^n$ with $P_*(d)=0$ contributes $d^L\kappa(d)v_d$ to the column at $L$, where $\kappa(d)=P_*'(d)/d^r$. Applying \eqref{eq:splitbil} to the partial fractions of $1/(A(v)A(yv))$ gives
\[
 \beta_j^L\mathbf w_L^{(j)}
 =c_j\kappa(1/\beta_j)v_{1/\beta_j}
 +\sum_i(\alpha_i\beta_j)^L C_i K_\eta(1/(\alpha_i\beta_j);y)
                       \kappa(\alpha_i)v_{\alpha_i}
 +O(|y|^L).
\]
The error includes the terms with $h\ge1$ and the modes $(y\alpha_i\beta_j)^L$. The vacuum component of the wedge tends to $\prod_j c_j\kappa(1/\beta_j)\ne0$. After division by this component, the $(I,J)$ minor carries a factor $\lambda_T^L$ and the error remains $O(|y|^L)=o(|\lambda_T|^L)$. In the comparison with \eqref{eq:ELasymp} the theta ratio cancels by \eqref{eq:ellcauchy}, giving
\begin{equation}\label{eq:openleft}
 \frac{l_{0,T}}{l_{0,0}}
  =\frac{\prod_{i\in I}\kappa(\alpha_i) C_i}
         {\prod_{j\in J}\kappa(1/\beta_j)c_j}\,
     \mathcal{K}_y(1/\alpha_I,1/\beta_J),
\end{equation}
which continues meromorphically to $0<|y|<1$ and $|\alpha_i\beta_j|<1$ by \eqref{eq:L}.

\paragraph{Combining the two residues.}
From the root products, each paired $(i,j)$ satisfies
\[
 \frac{b_{\alpha_i}\kappa(\alpha_i) C_i}{\kappa(1/\beta_j)c_j}
       =-\frac{\mathsf{L}_i \mathsf{R}_j}{\alpha_i\beta_j}.
\]
Multiplying \eqref{eq:openright} and \eqref{eq:openleft} gives a factor $\lambda_T^{s-1}y^{\binom s2}$ in addition to the $\mathsf L_i,\mathsf R_j$ and the determinants $\mathcal K_x^T\mathcal K_y$. The pair monomials in \eqref{eq:ellcauchy} supply $\prod_{l<h} y/D_{i_h j_h}^2$. Using $\theta(1/D_{ij};x)=-\theta(D_{ij};x)/D_{ij}$ and $\theta(y/D_{ij};y)=\theta(D_{ij};y)$ gives \eqref{eq:HT}, with sign $(-1)^{s^2}=(-1)^s$. Thus $\mathcal{H}_T=l_{0,T}r_{s,T}/(l_{0,0}r_{0,0})$.

Since the monomials $D_T$ are distinct for independent sources, we may compare the coefficients of $(x^bD_T)^R$ under $x\leftrightarrow y$ as in Section~\ref{s:annuli}. The symmetry of $I_R[h]/I_{\mathrm{st}}[h]$ gives $q^{sb}l_{b,T}/l_{0,T}=\mathcal F^x_{b,T}$, which yields \eqref{eq:closedstack} upon substitution in \eqref{eq:stack}. We remove the auxiliary parameters after summing each level, as justified by \eqref{eq:recurrence}.

\subsection{Equivariant Grassmannian representation}\label{ap:grass}

When several tubes have equal charges, the individual terms of \eqref{eq:HT} carry Weyl denominators $(1-\delta_m^\pm/\delta_i^\pm)$ that cancel upon summing over subsets of fixed size $s$. One can write this grouped sum directly as an equivariant pushforward over a compact space with no individual Weyl denominators. For any character $V$, let $V^\vee$ invert each monomial, and write
\begin{equation}\label{eq:cTpleth}
 c=\frac{x}{1-x}+\frac{y}{1-y},\qquad
 \mathcal{T}(w)=\frac{(1-w)^2}{w}\,\PE\big[-c(w+w^{-1}-2)\big] .
\end{equation}
Let $\mathcal{U}_+$ and $\mathcal{U}_-$ be the two color spaces with weights $\delta_i^+$ and $\delta_j^-$. On
\begin{equation}\label{eq:Xsdef}
 X_s=\mathrm{Gr}(s,\mathcal{U}_+^\vee)\times
                  \mathrm{Gr}(s,\mathcal{U}_-^\vee),
\end{equation}
let $S_\pm^\vee$ denote the tautological rank-$s$ subbundles and $Q_\pm^\vee$ their quotients, with dual bundles $S_\pm=(S_\pm^\vee)^\vee$ and $Q_\pm=(Q_\pm^\vee)^\vee$. Put $\mathcal{D}_s=\det S_+\otimes\det S_-$, $V_s=S_+-S_-^\vee$, $E_s=S_+\otimes Q_-+Q_+\otimes S_-$, and $\Lambda_{-1}E_s=\sum_{j\ge0}(-1)^j\Lambda^j E_s$. For fixed $s,a,b$, the grouped sum in \eqref{eq:closedstack} before $q^{ab}y^{aR}x^{bR}$ equals
\begin{equation}\label{eq:grass}
 (-1)^s\chi_{\mathrm{eq}}\left(X_s,\,
   \mathcal{D}_s^{R+s}\Lambda_{-1} E_s\,
   \PE[-c V_s V_s^\vee]\,
   \mathcal{F}^y_a(S,Q)\mathcal{F}^x_b(S,Q)\right),
\end{equation}
where $\chi_{\mathrm{eq}}$ is the equivariant Euler characteristic evaluated by fixed-point localization (equivalently, the Grassmannian alternant formula), $\mathcal{F}^y_a(S,Q)$ and $\mathcal{F}^x_b(S,Q)$ are the symmetric functions of the selected weights $S_\pm$ and unselected weights $Q_\pm$ in \eqref{eq:flipint}, and the plethystic factor is understood meromorphically.

At the torus fixed points indexed by pairs $T=(I,J)$ with $|I|=|J|=s$, the cotangent denominators supply $\prod_{i\in I,m\notin I}(1-\delta_m^+/\delta_i^+)$ and its $(\delta^-,J)$ partner, while $\Lambda_{-1}E_s$ supplies $\prod_{i\in I,j\notin J}(1-D_{ij})\prod_{i\notin I,j\in J}(1-D_{ij})$, cancelling all internal pair factors in \eqref{eq:HT}. The $2\binom s2$ same-set pairs give sign $+1$, each selected opposite pair leaves one factor $D_{ij}$ producing $D_T^s$, and the remaining plethystic exponent is $-cV_sV_s^\vee$, giving \eqref{eq:grass}.

With independent sources, each node integral is holomorphic across the same-sign diagonals in its own chamber \eqref{eq:flipch}. This excludes pure diagonal poles by meromorphic continuation. Away from other polar divisors, multiplying the fixed-point sum by the Vandermondes in $\delta^+$ and $\delta^-$ gives a holomorphic alternant in each set, hence a multiple of both Vandermondes.

\section{Meromorphic continuation of giant-node integrals}\label{ap:mero}

\subsection{The giant graviton integral for the first family}\label{ap:germproof}

We verify directly that the rank-$K$ giant integral with insertion \eqref{eq:giant} extends to a meromorphic function of $D$ at fixed nome $x$, matching its small-$D$ expansion. In its Frobenius expansion with $Y=1/y$, occupied fermionic momenta $n_1<\cdots<n_K$ carry weights $Y^{n_i}/(1+x^{n_i})$. For a single color, the Fourier coefficients of \eqref{eq:giant} are
\begin{equation}\label{eq:fourier_giant}
 y\,\mathbf{1}_{n=0}+
 (1-y)\frac{1-D}{1-D/y}\,\big(\sqrt{D/y}\,\big)^{|n|}.
\end{equation}
Expanding the $K\times K$ minor by permutations, every cut between consecutive momenta is crossed equally often in both directions, so the exponent of $D/y$ in each term is a nonnegative integer linear combination of the consecutive gaps $n_{i+1}-n_i$.

Split $(n_1,\ldots,n_K)$ into its negative, zero, and positive parts. For each nonzero momentum, expand $1/(1+x^{n_i})$ geometrically in $x^{|n_i|}$ (starting at power $1$ on the negative side), introducing geometric indices $A_i\ge0$ (or $A_i\ge1$ for $n_i<0$). Parameterize the momenta by distances from zero and successive outward positive gaps on each side, splitting any gap across zero into the two distances from zero. Summing over each independent positive gap produces a factor $w/(1-w)$ with $w=Y^{\pm j}x^{\mathcal{A}}(D/y)^b$, where $1\le j\le K$, $b\ge0$, and $\mathcal{A}$ sums the geometric indices $A_i$ outside that gap.

On any compact subset of the $D$-plane avoiding the poles of the finitely many small-$\mathcal{A}$ denominators, the sums over $A_i$ converge normally because every numerator retains at least $|x|^{\sum_i A_i}$. This defines a meromorphic continuation in $D$ at fixed nome $x$ matching the small-$D$ expansion, and hence agrees with the locally meromorphic transfer-matrix function $F_K^y(D)$ in Section~\ref{ss:rank2}.

\subsection{Individual terms for concentric tubes}\label{ap:occupancy}

For each term in Section~\ref{ss:localdisp} we first deform the $y$-node contour to the unit circle. Along the ray of color $i\notin I\cup J$ we vary the radius of the contour and $|\alpha_i|$ by the same factor, rescaling $\beta_i$ inversely to keep $\alpha_i\beta_i$ fixed. This preserves $v/\alpha_i$ and $\beta_i v$ on the ray, so no pole of the insertion crosses the contour. The rays have distinct phases, and the argument of Section~\ref{ss:localdisp} keeps the pair poles off the contour.

Choose a generic starting point away from the poles of the resulting unit-circle integral. We work on a compact box in the logarithms of the moduli containing this point, with $0<|x|<1$ and all other parameters nonzero. After taking the meromorphic factors independent of the integration variables outside the integral, the denominators are products of binomials of the form $1-c v_i$, $1-c/v_i$, or $1-c v_i/v_j$. We write them as $1-c v^\gamma$, where $\gamma$ is an oriented incidence column for a graph on the $n$ integration variables $v_1,\ldots,v_n$ and one additional vertex assigned the value $1$.

Given an arbitrary bound $M>0$, keep finitely many binomials so that all remaining tail products are holomorphic on $|\log|v_i||\le M$ ($1\le i\le n$). Since successive powers of $x$ are uniformly small on the compact box, only finitely many retained factors can have $|c|\ge1$ initially. Orient each such factor to $|c|<1$ by inverting via $1-cv^\gamma=-cv^\gamma(1-c^{-1}v^{-\gamma})$. The retained coefficients after inversion are bounded on the compact box by a constant $K>1$ independent of $M$, since the additional factors retained as $M$ grows carry successively higher powers of $x$.

Index the retained factors by edges $e$, with incidence columns $\gamma_e$ restricted to the $n$ integration variables. Near the starting point the Laurent coefficient is a sum over nonnegative integral flows,
\[
 [v^b]\prod_e\frac{1}{1-c_e v^{\gamma_e}}
 =\sum_{\substack{f_e\ge0\\ \sum_e f_e\gamma_e=b}}\prod_e c_e^{f_e}.
\]
Multiplying by $\prod_\sigma(1-\prod_{e\in\sigma} c_e)$ over all simple directed cycles $\sigma$ produces a polynomial in the parameters $c_e$. Let $n_{\mathrm{cyc}}$ count these cycles and fix a monomial in the cleared product. If every edge of a cycle $\sigma$ carries exponent at least $n_{\mathrm{cyc}}$, the other cycles consume at most $n_{\mathrm{cyc}}-1$ units on each edge. Toggling $\sigma$ then pairs contributions of opposite sign. Discarding bounded-flow edges leaves an acyclic flow that decomposes into directed paths of length at most $n$, bounding its total weight by $n\|b\|_1+O(1)$ (which also holds directly for an acyclic graph).

Write $P_b$ for the Laurent coefficient after clearing the cycle denominators and $h_b^{\mathrm{hol}}$ for the Laurent coefficient of the holomorphic remainder, including the monomial shift from the inverted factors. The flow bound and Cauchy's estimate on $|\log|v_i||\le M$ give, for some fixed $d$,
\[
 |P_b|\le C(1+\|b\|_1)^d K^{n\|b\|_1},\qquad
 |h_{-b}^{\mathrm{hol}}|\le C'\exp(-M\|b\|_1/2).
\]
Taking $M>2n\log K$ gives normal convergence of $\sum_b P_b h_{-b}^{\mathrm{hol}}$ and hence meromorphic continuation at each node.

\section{Examples at finite rank}\label{ap:tests}

\paragraph{The first threshold.}
At $u=1$ the last sum in \eqref{eq:threshold} reduces to $-\binom{R+2m}{2}$. Adding the source-free coefficient \cite[eq.~(21)]{BDF} gives, for $m=2k$ and $R\ge0$,
\[
 [t^{m(m+R)}]\mathcal G_m(R)\big|_{u=1}
 =\binom{R+m}{m}+\binom{R+m-1}{m-1}-\binom{R+2m}{2} .
\]
By \eqref{eq:projectedwall}, the same formula holds for the leading Weyl projection of a stack at $m=2k_*$, with $R=N-r$. For a single tube with $(N,k)=(4,2)$ the coefficient of $t^{28}$ is $55-55=0$. The remainder after level $3$ starts at $t^{28}$ for generic $u$ and at $48t^{29}$ for $u=1$.

\begin{table}[htbp]
\centering\small
\begin{tabular}{cll}
\toprule
Level $m$ & Normalized level $\mathcal{G}_m(2)\big|_{u=1}$ & Restored level $I_1 I_\infty\PE[Aq^2]\,\mathcal{G}_m(2)\big|_{u=1}$\\
\midrule
$0$ & $1$ & $1+4t+9t^2+O(t^3)$\\
$1$ & $-4t^3+O(t^6)$ & $-4t^3-16t^4-36t^5+O(t^6)$\\
$2$ & $9t^8-5t^{10}+O(t^{11})$ & $9t^8+36t^9+76t^{10}+O(t^{11})$\\
$3$ & $-16t^{15}-7t^{16}+22t^{17}+O(t^{18})$ & $-16t^{15}-71t^{16}-150t^{17}+O(t^{18})$\\
$4$ & $-20t^{24}+34t^{25}-71t^{26}+O(t^{27})$ & $-20t^{24}-46t^{25}-115t^{26}+O(t^{27})$\\
$5$ & $-200t^{35}+208t^{36}-98t^{37}+O(t^{38})$ & $-200t^{35}-592t^{36}-1066t^{37}+O(t^{38})$\\
\bottomrule
\end{tabular}
\caption{Completed levels at $u=1$ for $(N,k)=(3,2)$. With the large-$N$ prefactor included, the first two terms at $m=4$ agree with \cite[eq.~(72)]{ISZ}.}
\label{tab:N3k2_levels}
\end{table}

For $(N,k)=(3,2)$ the five primitive Dyck paths of semilength four give the extremal terms $-5u^{\pm36}$ in $[t^{24}]\mathcal G_4(2)$. The individual integrals $F_K^x(q^2)$ for $1\le K\le5$ reproduce the expansions in \cite[eq.~(98)]{ISZ}.

In the $N=k=1$ example of Section~\ref{ss:loss}, the second family contributes $u^2/(1-u^2)^2$ at order $t^4$ and $u+u^{-1}$ at order $t^5$ by \eqref{eq:Hexpand}. Combining the two families gives
\begin{align*}
 [t^4]\mathcal G_2(0)&=-(u^6+u^2+u^{-2}+u^{-6}),\\
 [t^5]\mathcal G_2(0)&=-u^9-u^7+u^5+u^3+2u+(u\leftrightarrow u^{-1}).
\end{align*}

\paragraph{Exact unrefined cancellation at negative $R$.}
Since $I_R[h]=0$ for $R<0$, \eqref{eq:bound} implies that the sum of the first $g$ levels is $O(t^{g(g+R)})$. At $k=1$ and $u=1$ ($x=y=t$), every normalized level $\mathcal{G}_m(R)|_{u=1}$ in fact truncates to a finite Laurent polynomial in $t$, and for $(N,k)=(-1,1)$ ($R=-2$) the partial sums telescope in closed form.

To see this, set $u_N=I_N[1]/I_\infty$ and $\ell_N=I^{\mathrm{bare}}_{N,1}/(H I_\infty)$ for $N\ge0$, where $H=(1+t)/(1-t)$. Taking $\xi=z t^{1/2}$ and $\xi\eta=t$ in \eqref{eq:grand} at $x=y=t$ gives
\[
 \Xi(z)=\prod_{j\in\bZ+\frac12}(1+z/\omega_j)
       =\sum_{N\ge0} A^{\mathrm{can}}_N z^N I_N[1],
 \qquad \omega_j=t^j+t^{-j},
\]
where $A^{\mathrm{can}}_N=t^{N^2/2}\theta(-t^{N+1};t^2)/\theta(-t;t^2)$ and $A^{\mathrm{can}}_{N+2}/A^{\mathrm{can}}_N=t^{N+1}$. With $\eta_j=z/(z+\omega_j)$, the insertion $p_1p_{-1}$ gives \cite{Drukker15}
\[
 \mathcal W(z)=\Xi(z)\sum_j\eta_j(1-\eta_{j+1})
             =\sum_{N\ge0} A^{\mathrm{can}}_N z^N I^{\mathrm{bare}}_{N,1},
\]
where we used \eqref{eq:easyward}. Put $\zeta_j=(t^j-t^{-j})/(z+\omega_j)$ and $c_t=(1+t)^2/t$. Summing
\[
 2(c_t-z^2)\eta_j\eta_{j+1}=z^2[H(\zeta_j-\zeta_{j+1})-\eta_j-\eta_{j+1}]
\]
over $j\in\bZ+\frac12$ gives $(c_t-z^2)\mathcal W=c_t z\Xi'-H z^2\Xi$, since $\sum_j\eta_j=z\Xi'/\Xi$ and $\zeta_j\to\mp1$ as $j\to\pm\infty$. Extracting $[z^{N+2}]$ gives
\begin{equation}\label{eq:unrefrec}
 \ell_N=u_N+t^N\big[(1+t)^2\ell_{N+2}-(N+2)(1-t^2)u_{N+2}\big].
\end{equation}
Substituting the unrefined vacuum expansion $u_N=\sum_{m\ge0}c_m(N)t^{m(N+m)}$ with $c_m(N)=[s^m](1-s)/(1+s)^{N+1}$ \cite{BDF} and matching levels via Section~\ref{s:annuli} shows that $\mathcal{G}_m(R)|_{k=u=1}=t^{m(m+R)}P_m(R+1;t)$, where $P_0=1$ and
\begin{equation}\label{eq:Pmrec}
 P_m(N;t)=t^m c_m(N)+(1+t)^2 P_{m-1}(N+2;t)-(N+2)(1-t^2)t^{m-1}c_{m-1}(N+2)
\end{equation}
for $m\ge1$. By induction, $P_m(N;t)$ is a polynomial in $N$ and $t$ of $t$-degree at most $2m$. Since \eqref{eq:recurrence} at $u=1$ makes every stripped coefficient polynomial in $R$, this holds for all integers $R$. Putting $w=s(1+t)^2/(1+st)^2$ (so $1-w=(1-s)(1-t^2s)/(1+st)^2$) and iterating \eqref{eq:Pmrec} at $N=-1$ ($R=-2$) yields the generating function
\begin{align}
 \sum_{m\ge0}P_m(-1;t)s^m
 &=(1-st)\left[1+\sum_{j\ge1}\left(1-(2j-1)\frac{1-t}{1+t}\right)w^j\right]\notag\\
 &=1-st+2s(1+t)\left[\frac{t}{(1-t^2s)^2}-\frac{s}{(1-s)^2}\right],\label{eq:PmGF}
\end{align}
and therefore the exact levels and telescoping partial sums
\begin{align}
 \mathcal{G}_0(-2)\big|_{u=1}&=1,\qquad
 \mathcal{G}_1(-2)\big|_{u=1}=1+2t,\notag\\
 \mathcal{G}_m(-2)\big|_{u=1}&=2(1+t)\big[mt^{m^2-1}-(m-1)t^{m(m-2)}\big]\qquad (m\ge2),\notag\\
 \sum_{j=0}^{m}\mathcal{G}_j(-2)\big|_{u=1}&=2m(1+t)t^{m^2-1}\qquad (m\ge1).\label{eq:negrankex}
\end{align}
For example, the partial sums through $m=2$ and $m=3$ are $4t^3+4t^4$ and $6t^8+6t^9$. Since $g=m+1$ gives $g(g-2)=m^2-1$, the partial sums in \eqref{eq:negrankex} saturate the bound \eqref{eq:bound} at every cutoff $m\ge1$.

\paragraph{Higher levels.}
For $(N,k)=(3,2)$ the sum of \eqref{eq:double} through level $12$ reproduces the finite-rank fermion determinant through $t^{169}$ at generic $u$. The two extremal coefficients at level $12$ are
\[
 [t^{168}u^{\pm300}]\mathcal G_{12}(2)=-10946 .
\]
Removing the first and last steps of the primitive Dyck paths in Appendix~\ref{ap:sharpness} gives precisely the $10946$ walks of length $22$ from $0$ to $0$ at heights $0,\ldots,3$.

For two tubes with $R=1$ and charges $(2,1)$, $(3,1)$, $(3,2)$, or $(2,2)$, the sum through level $7$ in \eqref{eq:stack}, multiplied by $I_{\mathrm{st}}[h]$, agrees with the direct Fourier expansion of $I_R[h]$ through $t^{58}$ in every mode of $u$ and $z_1/z_2$.

\phantomsection

\end{document}